\documentclass[11pt]{article}

\usepackage[T1]{fontenc}
\usepackage[utf8]{inputenc} 
\usepackage{lmodern} 
\usepackage{microtype}
\usepackage{bbm}

\usepackage[margin=1in]{geometry}
\usepackage{setspace}
\usepackage{amsfonts,amsmath,amssymb,amsthm,mathtools,bm}
\mathtoolsset{showonlyrefs}
\numberwithin{equation}{section}
\makeatletter
\renewcommand*{\MT@newlabel}[1]{%
  \global\@namedef{MT_r_#1}{}%
  \global\@namedef{MT_r_{#1}}{}%
}
\makeatother

\usepackage{graphicx}
\usepackage{enumitem}
\setlist{nosep}

\usepackage[round]{natbib}

\usepackage[dvipsnames]{xcolor}
\usepackage{hyperref}
\hypersetup{
  colorlinks=true,
  linkcolor=MidnightBlue,
  citecolor=OliveGreen,
  urlcolor=RoyalBlue,
  pdfauthor={},
  pdftitle={}
}

\usepackage[nameinlink,capitalize,noabbrev]{cleveref}

\usepackage[title]{appendix}

\theoremstyle{plain}
\newtheorem{assumption}{Assumption}
\newtheorem{theorem}{Theorem}[section]
\newtheorem{lemma}[theorem]{Lemma}
\newtheorem{proposition}[theorem]{Proposition}

\theoremstyle{definition}

\theoremstyle{remark}

\newcommand{\mc}{\mathcal}
\newcommand{\mbb}{\mathbb}

\newcommand{\ve}{\varepsilon}

\DeclareMathOperator*{\argmin}{arg\,min}
\DeclareMathOperator{\E}{\mathbb{E}}
\DeclareMathOperator{\Var}{Var}

\begin{document}

\title{Gradient descent updates for a projection-based test of regression specification}

\author{
  Shota Takeishi\thanks{The author used ChatGPT (OpenAI) to assist with the development of theoretical arguments, computational implementation, and manuscript preparation. The author takes full responsibility for the content of this paper.} \\
  Department of Statistics and Data Science, Washington University in St.\ Louis \\
  \texttt{shota@wustl.edu}
}

\date{\today} 

\maketitle

\begin{abstract}
    Tests of regression specification assess whether the residual from a prespecified model has mean zero conditional on the regressors.
    Conditioning on a single index in place of the full regressor vector can mitigate the curse of dimensionality.
    Under the null, however, the projection direction for the single index is not uniquely determined.
    This ``lack of identification'' can complicate inference when the direction is chosen adaptively, and a global search over directions can be computationally demanding.
    To address these difficulties, we propose a computationally simple test that updates the direction using a fixed number of gradient descent steps.
    Under the null, the updated direction remains close to its starting value, yielding a tractable asymptotic null distribution.
    Under the alternative, the updates adaptively seek directions that reveal misspecification.
    We also establish the asymptotic validity of a wild bootstrap for approximating the finite-sample null distribution.
    We illustrate how the proposed method can be used to test for treatment effect heterogeneity in a randomized controlled trial.
\end{abstract}

\section{Introduction}\label{sec:intro}
Specification testing is an important complementary tool in regression analysis.
It assesses whether the conditional mean of the outcome given the regressors belongs to a prespecified class of functions.
Rejection of the null of correct specification provides evidence of misspecification and alerts researchers to the risk of drawing misleading conclusions from the fitted model.
Although a failure to reject does not, by itself, imply the correctness of the model, it can serve as a minimal requirement for the specified model to be considered adequate. 
Despite its long history \citep[see][for a review]{Gonzalez_etal2013test}, research on this topic remains active, driven in part by modern applications in causal inference \citep[e.g.,][]{HuangLintonZhang2022jbes,Sadatsafavi_etal2026statmed,DhawanAdityaGuo2026arxiv} and genomics \citep[e.g.,][]{Zhang_etal2021statmed}.

A well-known concern with such tests is the so-called ``curse of dimensionality,'' whereby their power can deteriorate when there are more than a few regressors \citep[e.g.,][]{LavergnePatilea2008joe}.
One possible remedy is to condition on a single index $X^{\top}\beta$ instead of the full vector of regressors $X$, where $\beta$ determines the projection direction \citep[e.g.,][]{ZhuLi1998amas,Escanciano2006et}.
More precisely, we consider the null hypothesis
\begin{equation}
    H_0: \mathbb{E}[Y - \mu(X; \theta_0) \mid X^{\top}\beta] = 0,
\end{equation}
where $\mu(X; \theta)$ is the prespecified regression function and $\theta_0$ is the true parameter value.
This reduction, however, introduces a new challenge. 
The zero conditional mean restriction holds for every projection direction $\beta$ under the null, leaving $\beta$ ``unidentified.'' 
Consequently, selecting $\beta$ adaptively from the data can lead to a nonstandard asymptotic null distribution of the test statistic, which may complicate inference.

To address this issue, we propose a local smoothing test that uses a fixed number of gradient descent updates to select the projection direction $\beta$.
Under the null hypothesis, each updated direction remains close to its prespecified starting value. 
This stability allows us to derive a tractable asymptotic null distribution for the test statistic without having to identify a unique projection direction.
Under the alternative, the updates aim to improve power by seeking directions $\beta$ along which the conditional mean $\mathbb{E}[Y - \mu(X;\theta_0)\mid X^{\top}\beta]$ varies more strongly with the index $X^{\top}\beta$.
To improve the approximation to the null distribution of the test statistic in finite samples, we also propose a wild bootstrap and establish its asymptotic validity.
As a motivating example, we consider how to use the proposed method to test for treatment effect heterogeneity in a randomized controlled trial (RCT).

The idea of using a fixed number of updates for a parameter that is unidentified under the null has a precedent in likelihood-based tests for the number of components in finite mixture models.
In their pioneering work, \cite{LiChenMarriott2009bmka} propose updating a parameter through a small number of expectation--maximization (EM) iterations and derive a tractable asymptotic null distribution for the resulting test statistic.
Subsequent work has extended this EM test in several directions within the framework of finite mixture models \citep[e.g.,][]{KasaharaShimotsu2012wp,ShenHe2015jasa}.
While the likelihood provides a natural objective for updating the unidentified parameter in finite mixture models, the choice of objective in our setting is less evident because the projection direction $\beta$ enters the conditional mean restriction only through the conditioning variable $X^{\top}\beta$. 
Our objective is based on a series approximation to the conditional mean of the regression residual given $X^{\top}\beta$.
As detailed later in Section~\ref{sec:proposed_method}, the gradient descent updates based on this objective are designed to keep $\beta$ close to its starting value under the null while allowing it to adapt under the alternative.

Conditioning on a single index $X^{\top}\beta$ has a long history as a means of dimension reduction in regression specification testing.
Because $\beta$ is unidentified under the null, a central question in the literature is how to handle the choice of projection direction.
One prominent approach is to compute a measure of lack of fit for each projection direction $\beta$ and then average these measures with respect to a prespecified distribution over the space of projection directions \citep[e.g.,][]{ZhuLi1998amas,Escanciano2006et,LavergnePatilea2012jbes,SunChenLiangRuppert2021ss}.
Averaging avoids the need to identify a unique direction under the null and allows greater weight to be given to directions where misspecification is expected \citep{LavergnePatilea2012jbes}. 
In practice, however, prior information about such directions may be limited.

As an alternative, several authors have proposed selecting projection directions $\beta$ adaptively from the data to improve power \citep[e.g.,][]{LavergnePatilea2008joe,Xia2009bmka,HanMaRenWang2023ss,TanLiuPengZhu2025arxiv}.
In particular, \citet{Xia2009bmka} regresses the fitted residuals on the covariate vector $X_i$ through a semiparametric single-index model, seeking the direction $\beta$ for which a function of $X_i^{\top}\beta$ predicts the residuals with the smallest mean squared error.
The paper establishes the consistency of the cross-validation rule for detecting lack of fit but leaves open the question of whether the proposed test is asymptotically valid.
\citet{LavergnePatilea2008joe} select $\beta$ by maximizing a sample criterion with an $L_0$ penalty for departing from a prespecified direction $\beta_0$.
The penalty favors that direction under the null, yielding a standard normal limit, while allowing the test to select a more informative direction under the alternative.
Despite this advantage, their procedure requires calibrating the $L_0$-type penalty, and the power of the test can be sensitive to this choice.
Moreover, both methods involve optimization over projection directions, which can pose computational challenges.
In contrast to these methods, our test adapts each starting direction through a small, fixed number of updates, each consisting of a least squares fit and a gradient descent step.
This computationally simple procedure can improve power under the alternative while preserving asymptotic validity under the null.

Our proposed method is motivated in part by the problem of testing for treatment effect heterogeneity in RCTs, as noted earlier.
Such testing is important for informing individualized treatment decisions, as apparent differences in treatment effects across subgroups may be spurious.
Many existing tests \citep[e.g.,][]{Crump_etal2008restat,TakeishiHe2026asad} require multivariate nonparametric regression, which can be unstable in samples of moderate size.
Our method avoids this difficulty by conditioning on a single index.
The supremum-type test of \cite{Dukes_etal2026jasa}, specifically designed to detect treatment effect heterogeneity, also avoids multivariate nonparametric regression.
Our approach has the additional advantage of readily accommodating more general specification tests for the conditional average treatment effect (CATE), as discussed in Section~\ref{sec:method:cate}.

The remainder of the paper is organized as follows.
Section~\ref{sec:method} introduces the basic setting and briefly reviews local smoothing tests and dimension reduction using a single index.
We then present the proposed test based on gradient descent updates, describe the wild bootstrap procedure, and illustrate how the test can be used to assess treatment effect heterogeneity in a randomized controlled trial.
Section~\ref{sec:theory} characterizes the asymptotic null distribution of the test statistic and establishes the validity of the wild bootstrap.
Section~\ref{sec:simulation} examines the finite-sample performance of the test through Monte Carlo simulations.
Finally, Section~\ref{sec:application} applies the test to real data.
All proofs are provided in the appendix.

\section{Method}\label{sec:method}
Let $\{ W_i \}_{i=1}^n$ be a random sample, where $W_i := (X_i, Z_i)$ is a copy of a random vector $W = (X, Z)$.
We allow the outcome of interest to depend on an unknown parameter to be estimated.
Specifically, for each $\gamma \in \mathbb{R}^{d_{\gamma}}$, define the scalar (pseudo-)outcome
$Y_i(\gamma) := \varphi (W_i; \gamma)$ for some known transformation $\varphi$.
In some applications, $\varphi$ does not depend on $\gamma$, in which case $Y_i(\gamma) = Y_i$ is simply the observed outcome.
Let $\hat{\gamma}$ be an estimator constructed from the sample, and suppose that $\hat{\gamma} \to_p \gamma_0$ for some limiting value $\gamma_0$.
The corresponding oracle pseudo-outcome $Y_i(\gamma_0)$ is generally infeasible.
Let $\mu(X_i; \theta)$ be a working regression specification for the conditional expectation $\mathbb{E}[Y_i(\gamma_0) \mid X_i]$, where $\mu(\cdot ; \cdot)$ is known up to the finite-dimensional parameter $\theta \in \mathbb{R}^{d_{\theta}}$.
Define $\theta_0$ to be a minimizer of the population least squares criterion $\mathbb{E} [ \{ Y_i(\gamma_0) - \mu(X_i; \theta) \}^2 ]$ over some parameter space $\Theta \subset \mathbb{R}^{d_{\theta}}$.
We test
\begin{equation}\label{eq:hypothesis}
    H_0: \mathbb{E}[Y_i(\gamma_0) \mid X_i] = \mu(X_i; \theta_0) \ a.s. \quad
    \text{against} \quad H_a: \mathbb{P} \left( \mathbb{E}[Y_i(\gamma_0) \mid X_i] \ne \mu(X_i; \theta_0) \right) > 0.
\end{equation}

\subsection{Local smoothing test and single-indexing}\label{sec:local_smoothing}
Our test builds on the local smoothing approach of \cite{zheng1996joe} and \cite{LiWang1998joe}.
One attractive feature of this approach is that it yields a tractable asymptotic null distribution that is unaffected by nuisance parameter estimation, in contrast to some empirical process-based approaches \citep[e.g.,][]{Escanciano2006et}.
It also avoids the need to explicitly fit an alternative regression model, as required by the approach of \cite{HardleMammen1993aos}.

We first estimate $\theta_0$ by minimizing the sample least squares criterion
\begin{equation}
    \hat{\theta} = \argmin_{\theta} \sum_{i = 1}^n \{ Y_i(\hat{\gamma}) - \mu(X_i; \theta) \}^2.
\end{equation}
For notational uniformity, we retain the notation
$Y_i(\hat{\gamma})$ even when the pseudo-outcome does not depend on
$\gamma$.
Let $U_i(\gamma, \theta) := Y_i(\gamma) - \mu(X_i; \theta)$ denote the residual.
The local smoothing test reformulates \eqref{eq:hypothesis} as
\begin{equation}
    H_0: \mathbb{E} \left[ \mathbb{E} \{ U_i(\gamma_0, \theta_0) \mid X_i\}^2 f_{X} (X_i) \right] = 0 \quad \text{against} \quad 
    H_a: \mathbb{E} \left[ \mathbb E \{ U_i(\gamma_0, \theta_0) \mid X_i \}^2 f_{X} (X_i) \right] > 0,
    \label{eq:hypothesis:reformulation}
\end{equation}
where $f_{X} (\cdot)$ denotes the density function of $X_i$.
Based on this reformulation, \cite{zheng1996joe} and \cite{LiWang1998joe} propose estimating
$\mathbb{E} \left[ \mathbb{E} \{ U_i(\gamma_0, \theta_0) \mid X_i\}^2 f_{X} (X_i) \right]$ by the $U$-statistic
\begin{equation}
    V_n = \frac{1}{n (n-1)} \sum_{i = 1}^n \sum_{j = 1, j \neq i}^n U_i (\hat \gamma, \hat \theta) U_j (\hat \gamma, \hat \theta) \frac{1}{h^{p}} K \left( \frac{X_i - X_j}{h} \right),
\end{equation}
where $K(\cdot)$ is a kernel function for density estimation and $h$ is a user-specified bandwidth.
The local smoothing test statistic is then defined as
\begin{equation}
    I_n := \frac{n h^{p/2} V_n}{\sqrt{\hat \Sigma_n}}, \
    \text{where} \ \hat \Sigma_n = \frac{2}{n (n-1)} \sum_{i = 1}^n \sum_{j = 1, j \neq i}^n U_i^2 (\hat \gamma, \hat \theta) U_j^2 (\hat \gamma, \hat \theta) \frac{1}{h^p} K^2 \left( \frac{X_i - X_j}{h} \right).
\end{equation}
Under the null hypothesis and suitable regularity conditions, $I_n$ converges in distribution to a standard normal random variable.
Consequently, the test can be implemented using either this asymptotic approximation \citep{zheng1996joe} or a bootstrap procedure \citep{LiWang1998joe}.

One concern with this test is the curse of dimensionality: its power is known to deteriorate when $p$ is not small \citep[e.g.,][]{LavergnePatilea2008joe}.
To address this problem, several authors \citep[e.g.,][]{Escanciano2006et,LavergnePatilea2008joe,Xia2009bmka} have proposed a projection approach based on the following null hypothesis
\begin{equation}\label{eq:projected_hypothesis}
    H_0: \mathbb{E} [ U_i (\gamma_0, \theta_0) \mid X_i^{\top} \beta ] = 0 \ a.s., \ \text{for all} \ \beta \in \mathbb{R}^p.
\end{equation}
Although the conditioning variable is now one-dimensional, the resulting null hypothesis is equivalent to the original null hypothesis in \eqref{eq:hypothesis}.
This follows from Lemma~2.1(A) of \cite{LavergnePatilea2008joe}, which states that
\begin{equation}
    \mathbb{E}[U_i(\gamma_0, \theta_0) \mid X_i] = 0 \ a.s. \iff \mathbb{E}[U_i(\gamma_0, \theta_0) \mid X_i^{\top}\beta] = 0 \ a.s. \ \text{for all} \ \beta \in \mathbb{R}^p. \label{eq:equivalence}
\end{equation}
However, the choice of $\beta$ poses a new practical challenge.
Ideally, we would adaptively estimate a direction $\beta_0$ along which $\mathbb{E} [ U_i(\gamma_0, \theta_0) \mid X_i^{\top} \beta_0 ]$ exhibits substantial variation under the alternative hypothesis.
Denoting the resulting estimator by $\hat{\beta}$, we would then expect high power for the test based on
$I_n(\hat{\beta}) = nh^{1/2}V_n(\hat{\beta})/\sqrt{\hat{\Sigma}_n(\hat{\beta})}$, where, for $\beta \in \mbb{R}^{p}$,
\begin{equation}
    \begin{split}
        V_n(\beta) & = \frac{1}{n (n-1)} \sum_{i = 1}^n \sum_{j = 1, j \neq i}^n U_i (\hat \gamma, \hat \theta) U_j (\hat \gamma, \hat \theta) \frac{1}{h} K \left( \frac{X_i^{\top} \beta - X_j^{\top} \beta}{h} \right), \\
        \hat{\Sigma}_n(\beta) & = \frac{2}{n (n-1)} \sum_{i = 1}^n \sum_{j = 1, j \neq i}^n U_i^2 (\hat \gamma, \hat \theta) U_j^2 (\hat \gamma, \hat \theta) \frac{1}{h} K^2 \left( \frac{X_i^{\top} \beta - X_j^{\top} \beta}{h} \right).
    \end{split}
\end{equation}
Under the null hypothesis, however, such an ``oracle'' direction $\beta_0$ is not uniquely determined because $\mathbb{E}[ U_i(\gamma_0, \theta_0) \mid X_i^{\top} \beta ] = 0$ for every $\beta$.
Consequently, a data-adaptive estimator $\hat{\beta}$ may not converge to a unique deterministic limit.
The instability caused by this ``lack of identification'' can lead to a nonstandard asymptotic distribution for $I_n(\hat{\beta})$, thereby complicating inference.

\subsection{Proposal: gradient descent updates}\label{sec:proposed_method}
To address the lack of identification in the projection-based approach, we propose a procedure that updates $\beta$ using gradient descent.
The key idea is to design the updates to move $\beta$ toward directions along which $\mathbb{E}[U_i(\gamma_0, \theta_0) \mid X_i^{\top}\beta]$ exhibits greater variation under the alternative hypothesis while keeping $\beta$ close to its starting value under the null.
We first describe the procedure in detail and then explain the intuition behind it.

Fix an integer $L \ge 1$ and choose $L$ nonrandom initial directions $\beta_1^{(0)}, \dots, \beta_L^{(0)} \in \mathbb{R}^p$.
For each $\ell = 1, \dots, L$, we perform the following iterative procedure.
At iteration $k$, given the current direction $\beta^{(k-1)}_{\ell}$, we consider the following series approximation
\begin{equation}
    \mathbb{E}[U_i(\gamma_0, \theta_0) \mid X_i^{\top}\beta] \approx \alpha_1 q_1(X_i^{\top}\beta) + \dots + \alpha_R q_R(X_i^{\top}\beta), \label{eq:working_model}
\end{equation}
where $q(\cdot) := (q_1(\cdot), \dots, q_R(\cdot))^{\top}$ is a vector of $R$ prespecified basis functions and $\alpha = (\alpha_1, \dots, \alpha_R)^{\top}$ is the corresponding coefficient vector.
With the aim of reducing the mean squared loss $\mathbb{E}[\{ U_i(\gamma_0, \theta_0) - \mathbb{E}[U_i(\gamma_0, \theta_0) \mid X_i^{\top}\beta] \}^2]$, we update $\beta^{(k-1)}_{\ell}$ to $\beta^{(k)}_{\ell}$ as follows.
Given the current direction $\beta_\ell^{(k-1)}$, we first estimate the series coefficient vector by least squares.
\begin{equation}
    \hat{\alpha}
    :=
    \arg\min_{a\in\mathbb{R}^R}
    \frac{1}{n}\sum_{i=1}^n
    \left\{
        U_i(\hat{\gamma},\hat{\theta})
        -
        a^\top q
        (X_i^\top\beta_\ell^{(k-1)})
    \right\}^2.
\end{equation}
Holding $\hat{\alpha}$ fixed, we then take a gradient
descent step to reduce the residual sum of squares:
\begin{equation}\label{eq:gdupdate}
    \begin{split}
    \beta^{(k)}_{\ell} &= \beta^{(k-1)}_{\ell} - \eta_k \nabla_{\beta} \frac{1}{n} \sum_{i = 1}^n (U_i(\hat{\gamma}, \hat{\theta}) - \hat{\alpha}^{\top}q(X_i^{\top}\beta))^2 \big|_{\beta = \beta^{(k-1)}_{\ell}}, \\
    &= \beta^{(k-1)}_{\ell} + 2 \eta_k \frac{1}{n} \sum_{i = 1}^n (U_i(\hat{\gamma}, \hat{\theta}) - \hat{\alpha}^{\top}q(X_i^{\top}\beta^{(k-1)}_{\ell})) \hat{\alpha}^{\top} q'(X_i^{\top}\beta^{(k-1)}_{\ell}) X_i,
    \end{split}
\end{equation} 
where $\eta_k > 0$ is the step size and $q'(\cdot) = (q'_1 (\cdot), \dots, q'_R (\cdot))^{\top}$ collects the derivatives of the basis functions.
After $K$ updates, we obtain the final direction $\beta^{(K)}_{\ell}$ and compute $I_n(\beta^{(K)}_{\ell})$ for each $\ell = 1, \dots, L$.
Using the $L$ direction-specific statistics $I_n(\beta_{1}^{(K)}), \dots, I_n(\beta_{L}^{(K)})$, we define the proposed test statistic as
\begin{equation}
    T_n := \max_{1 \le \ell \le L} |I_n(\beta_{\ell}^{(K)})|. \label{test_statistic}
\end{equation}

The construction of the test statistic is motivated by the following intuition.
Under the null hypothesis, $\mathbb{E}[U_i(\gamma_0, \theta_0) \mid X_i^{\top}\beta] = 0$ for every $\beta$.
Hence, the estimated coefficient vector $\hat{\alpha}$ in the series approximation \eqref{eq:working_model}, and therefore the resulting gradient, should be close to zero.
Consequently, after a fixed number of gradient descent updates, $\beta^{(K)}_{\ell}$ is expected to remain close to its fixed initial value $\beta^{(0)}_{\ell}$.
We therefore expect the null distribution of $T_n$ to be close to that of $\max_{1 \le \ell \le L} |I_n(\beta^{(0)}_{\ell})| $, which does not suffer from the lack of identification.
In contrast, under alternatives for which $\mathbb{E}[U_i(\gamma_0,\theta_0)]=0$, it follows from \eqref{eq:equivalence} that there exists a direction $\beta$ along which the projected conditional mean $m(X_i^{\top}\beta) = \mathbb{E}[U_i(\gamma_0, \theta_0) \mid X_i^{\top}\beta]$ exhibits some variation.
Directions associated with greater variation in $m(X_i^{\top}\beta)$, or equivalently, with larger values of $\Var(m(X_i^{\top}\beta))$, are expected to yield higher power.
Recall that the gradient descent update seeks a direction $\beta$ that reduces the mean squared loss $\mathbb{E}[\{ U_i(\gamma_0, \theta_0) - m(X_i^{\top}\beta) \}^2]$.
By the law of total variance,
\begin{equation}
    \Var(m(X_i^{\top}\beta)) = \Var(U_i(\gamma_0, \theta_0)) - \E[\{ U_i(\gamma_0, \theta_0) - m(X_i^{\top}\beta) \}^2].
\end{equation}
Because the first term on the right-hand side does not depend on $\beta$, minimizing the mean squared loss is equivalent to maximizing the variance on the left-hand side.
We therefore expect the gradient descent updates to move $\beta^{(k)}_{\ell}$ toward directions along which $m(X_i^{\top}\beta)$ exhibits greater variation, thereby improving the power of the test.

\subsection{Bootstrap}\label{sec:method:bootstrap}
To better approximate the null distribution in finite samples, we recommend obtaining critical values for the proposed test using a wild bootstrap inspired by \cite{LiWang1998joe}.
The bootstrap generates outcomes around the fitted null model, holding the covariates $X_i$ and the nuisance parameter estimate $\hat{\gamma}$ fixed throughout resampling.
For $i = 1, \dots, n$, let $\hat{U}_i := Y_i(\hat \gamma) - \mu(X_i; \hat{\theta})$ denote the $i$th residual from the original sample.

For each bootstrap replication $b = 1, \dots, B$, generate independent and identically distributed bounded weights
$\xi_{b,1}, \dots, \xi_{b,n}$ that are independent of the original sample
$\{W_i\}_{i=1}^n$ and satisfy
\begin{equation}
    \E[\xi_{b, i}] = 0, \quad \E[\xi_{b, i}^2] = 1.
\end{equation}
For example, under Mammen's two-point distribution \citep{Mammen1993aos}, each weight takes the values $(1-\sqrt{5})/2$ and $(1+\sqrt{5})/2$ with probabilities $(\sqrt{5}+1)/(2\sqrt{5})$ and $(\sqrt{5}-1)/(2\sqrt{5})$, respectively.
Using these weights and the original residuals, construct the bootstrap outcomes
\begin{equation}
    Y^*_{b,i} = \mu(X_i; \hat{\theta}) + \xi_{b,i}\hat U_i,
    \qquad i = 1, \dots, n.
\end{equation}
Then, using the bootstrap sample $\{(Y^*_{b,i},X_i)\}_{i=1}^n$, obtain the least-squares estimate
\begin{equation}
    \hat{\theta}^*_b
    = \argmin_{\theta}
    \frac{1}{n}\sum_{i=1}^n
    \{Y^*_{b,i} - \mu(X_i;\theta)\}^2,
\end{equation}
and define the bootstrap residuals $\hat U^*_{b,i} := Y^*_{b,i} - \mu(X_i;\hat{\theta}^*_b)$ for $i = 1, \dots, n$.
To construct the bootstrap test statistic $T^*_{n,b}$, repeat the procedure leading to \eqref{test_statistic}, replacing $U_i(\hat{\gamma},\hat{\theta})$ with $\hat U^*_{b,i}$.
In particular, rerun the gradient descent updates from the same fixed initial directions, using the same basis functions, step sizes, and number of updates.
Recompute both the kernel numerator and the variance estimator at the resulting bootstrap directions, using the same bandwidth.
At significance level $\alpha \in (0,1)$, use the empirical $(1-\alpha)$-quantile of $\{T^*_{n,b}\}_{b=1}^B$ as the critical value and reject the null hypothesis when $T_n$ exceeds this value.

\subsection{Testing for treatment effect heterogeneity in an RCT}\label{sec:method:cate}
We conclude this section by illustrating how the proposed test can be used to assess treatment effect heterogeneity in an RCT.
We formalize the setting using the potential outcomes framework \citep{Rubin1974education}.
In our general notation, each observation is $W_i = (X_i, Z_i)$, where $X_i$ is a vector of baseline covariates.
The pair $Z_i = (R_i, A_i)$ comprises the observed response $R_i$ and the treatment indicator $A_i \in \{0, 1\}$.
For $a \in \{0, 1\}$, let $R_i(a)$ denote the potential response of unit $i$ under treatment assignment $a$, so that $R_i = A_i R_i(1) + (1 - A_i) R_i(0)$.
We impose the randomization assumption that $A_i$ is independent of $(R_i(0), R_i(1), X_i)$, with $\mathbb{P}(A_i = 1) = p_0 \in (0, 1)$.
We are interested in testing whether the conditional average treatment effect (CATE) varies with $X_i$.
Let $\theta_0=\mathbb{E}[R_i(1)-R_i(0)]$ denote the average treatment effect (ATE).
The null hypothesis is
\begin{equation}
    H_0:\quad \mathbb{E}[R_i(1)-R_i(0)\mid X_i]=\theta_0 \ a.s.
\end{equation}

To formulate this testing problem within our general framework, we construct a pseudo-outcome from the observed data using arm-specific linear regression adjustment \citep{Tsiatis_etal2008statmed}. 
Such adjustment can improve the asymptotic precision of ATE estimation even when the arm-specific linear models are misspecified \citep{Lin2013aoas}.
Specifically, for $\tilde{X}_i = (1, X_i)$ and $\gamma=(p, \kappa,\rho)$, define
\begin{equation}
    Y_i(\gamma) = \tilde{X}_i^\top(\kappa-\rho) + \frac{A_i}{p} (R_i-\tilde{X}_i^\top\kappa) - \frac{1-A_i}{1-p} (R_i-\tilde{X}_i^\top\rho).
\end{equation}
We estimate $\kappa$ and $\rho$ by $\hat{\kappa}$ and $\hat{\rho}$, respectively, using separate least squares regressions of $R_i$ on $\tilde{X}_i$ in the treatment and control arms.
If the treatment assignment probability $p_0$ is known from the trial design, we set $\hat{p} = p_0$.
Alternatively, we can estimate $p$ by the observed treatment proportion $\hat{p} = \frac{1}{n} \sum_{i=1}^n A_i$.
Under mild conditions, $\hat{\gamma} = (\hat{p}, \hat{\kappa}, \hat{\rho})$ converges in probability to $\gamma_0 = (p_0, \kappa_0, \rho_0)$ for some vectors $\kappa_0$ and $\rho_0$.

Under our randomization assumption, the CATE can be expressed as
\begin{equation}
    \mathbb{E}[R_i(1) - R_i(0) \mid X_i] = \mathbb{E}[Y_i(\gamma_0) \mid X_i],
\end{equation}
and the ATE $\theta_0$ is the unique minimizer of $\mathbb{E}[ \{ Y_i(\gamma_0) - \theta \}^2 ]$ over $\theta \in \mathbb{R}$.
In this setting, \eqref{eq:hypothesis} and \eqref{eq:equivalence} apply with $\mu(X_i; \theta) = \theta$ and $U_i(\gamma, \theta) = Y_i(\gamma) - \theta$, respectively.
We can therefore apply the proposed test directly to this constant-mean specification, estimating the ATE $\theta_0$ by the sample mean of the pseudo-outcomes, $\hat{\theta} = \frac{1}{n} \sum_{i = 1}^n Y_i(\hat{\gamma})$.

Although we focus here on testing whether the CATE is constant, the proposed test also accommodates other parametric specifications $\mu(X_i;\theta)$.
Such specifications make it easier to understand how treatment effects vary with patient characteristics and to guide treatment decisions based on the sign and magnitude of the CATE.
Several interpretable and parsimonious models have been proposed for the CATE, including the linear specification $\tilde{X}_i^{\top}\theta$ \citep{Tian_etal2014jasa} and the change-plane specification $\theta^{(1)} \mathbbm{1} (\tilde{X}_i^{\top}\theta^{(2)} > 0)$ with $\theta = (\theta^{(1)}, \theta^{(2)})$ \citep{FanSongLu2017jasa}.
It is therefore important to assess the fit of a proposed CATE model before using it to interpret treatment effect heterogeneity or guide treatment decisions.

\section{Theory}\label{sec:theory}
We first derive the asymptotic null distribution of the test statistic $T_n$, defined in \eqref{test_statistic}.
Subsequently, we establish the consistency of the bootstrap.
Let $\| \cdot \|$ denote the Euclidean norm for vectors and the Frobenius norm for matrices.
We collect the parameters in the vector $\lambda := (\gamma^{\top}, \theta^{\top})^{\top}$.
Assuming appropriate differentiability, let $\nabla_{\lambda} U(\tilde{\gamma}, \tilde{\theta})$ and $\nabla_{\lambda^2} U(\tilde{\gamma}, \tilde{\theta})$ denote, respectively, the gradient vector and Hessian matrix of $U(\gamma, \theta)$ with respect to $\lambda$, evaluated at $\lambda = (\tilde{\gamma}^{\top}, \tilde{\theta}^{\top})^{\top}$.
All limits are taken as $n \to \infty$ unless otherwise stated.

\subsection{The asymptotic null distribution}\label{sec:theory:null}
In addition to the basic setting described in Section~\ref{sec:method}, we introduce the following assumptions to derive the asymptotic null distribution of the test statistic $T_n$.

\begin{assumption}[Moment and differentiability]\label{as:moment}
    $(i)$ $\mathbb{E}[\| X \|^{4 + \delta}]$ is finite for some $\delta>0$;
    $(ii)$ $U(\gamma, \theta)$ is twice continuously differentiable with respect to $\lambda$;
    $(iii)$ $U(\gamma_0, \theta_0)$ and $\| \nabla_{\lambda} U (\gamma_0, \theta_0) \|$ are both sub-Gaussian random variables;
    $(iv)$ for a sufficiently small neighborhood $\tilde{\Lambda}$ of $\lambda_0 = (\gamma_0^{\top}, \theta_0^{\top})^{\top}$, there exists a sub-Gaussian random variable $M$ such that $\sup_{\lambda \in \tilde{\Lambda}} \| \nabla_{\lambda^2} U(\gamma, \theta) \| \le M$.
\end{assumption}

\begin{assumption}[Kernel and bandwidth]\label{as:kernel}
    $(i)$ the kernel function $K: \mathbb{R} \mapsto \mathbb{R}$ is non-negative, bounded and symmetric with $\int K(z) dz = 1$ and $\int |z| K(z) dz < \infty$;
    $(ii)$ $K$ is Lipschitz continuous and of bounded 1-variation:
    \[
       \nu_1(K) :=  \sup \left\{ \sum_{l = 1}^L |K(x_l) - K(x_{l-1})|: -\infty < x_0 < \dots < x_{L} < \infty, L \in \mathbb{N} \right\} < \infty;
    \]
    $(iii)$ the bandwidth $h$ satisfies $h \to 0$ and $n h^{3/2} \to \infty$.
\end{assumption}

\begin{assumption}[First-stage estimation]\label{as:first}
    $\hat{\gamma} - \gamma_0 = O_p(n^{-1/2})$, and $\hat{\theta} - \theta_0 = O_p(n^{-1/2})$.
\end{assumption}

\begin{assumption}[Single direction]\label{as:single_direction}
    For any initial direction $\beta_{\ell}^{(0)} (\ell = 1, \dots, L)$, the following conditions hold:
    $(i)$ $\beta_{\ell}^{(0)}$ is non-random; 
    $(ii)$ there exists a positive $\delta$ such that, for all $b$ with $\| b - \beta_{\ell}^{(0)} \| < \delta$,
    $X_i^{\top}b$ has convex support and a density function $f_{X^{\top}b}(x)$ with respect to Lebesgue measure satisfying
    $\sup_{\| b - \beta^{(0)}_{\ell} \| < \delta, s \in \mathbb{R}} f_{X^{\top}b} (s) < \infty$;
    $(iii)$ the function $\sigma^2_{\ell} (\cdot) := \mathbb{E}[U(\gamma_0, \theta_0)^2 \mid X^{\top}\beta^{(0)}_{\ell} = \cdot]$ is bounded and satisfies $\mathbb{E}[\sigma_{\ell}^2(X^{\top}\beta^{(0)}_{\ell})] > 0$;
    $(iv)$ there exists a finite constant $G$ such that, for any $s, t \in \mathbb{R}$, $\| f_{X^{\top}\beta^{(0)}_{\ell}} (s) \sigma_{\ell}^2 (s) - f_{X^{\top}\beta^{(0)}_{\ell}} (t) \sigma_{\ell}^2 (t) \| \le G \| s - t \|$;
    $(v)$ the function $\tau^4_{\ell} (\cdot) := \mathbb{E}[U(\gamma_0, \theta_0)^4 \mid X^{\top}\beta^{(0)}_{\ell} = \cdot]$ is bounded.
\end{assumption}

\begin{assumption}[Cross-direction]\label{as:cross_direction}
    For any $\ell, m = 1, \dots, L$ with $\ell \neq m$, the following conditions hold:
    $(i)$ $(X^{\top}\beta^{(0)}_{\ell}, X^{\top}\beta^{(0)}_m)$ has a bounded joint density function $f_{\ell, m} (\cdot, \cdot)$ with respect to Lebesgue measure on $\mathbb{R}^2$;
    $(ii)$ the function $\sigma^2_{\ell, m}(\cdot, \cdot) = \mathbb{E}[U^2(\gamma_0, \theta_0) \mid X^{\top}\beta^{(0)}_{\ell} = \cdot, X^{\top}\beta^{(0)}_{m} = \cdot]$ is bounded.
\end{assumption}

\begin{assumption}[Gradient descent updates]\label{as:gdupdate}
    $(i)$ The number $R$ of basis functions is fixed, and $q(\cdot) = (q_1(\cdot), \dots, q_R(\cdot))^{\top}$ is continuously differentiable.
    There exists a finite constant $C_0$ such that $\sup_{s \in \mathbb{R}} \{ \| q(s) \| + \| q'(s) \| \} \le C_0$ and $\| q'(s) - q'(t) \| \le C_0 \| s - t \|$ for all $s, t \in \mathbb{R}$;
    $(ii)$ for each $\ell = 1, \dots, L$, there exists a $\delta > 0$ such that the minimum eigenvalue of $\mathbb{E}[q(X_i^{\top}\beta) q(X_i^{\top}\beta)^{\top}]$ is bounded away from zero uniformly over $\beta \in \{ \beta: \| \beta - \beta^{(0)}_{\ell} \| \le \delta \}$;
    $(iii)$ the step size $\eta_k > 0$ is bounded by some finite constant $\eta$.
\end{assumption}

The twice continuous differentiability requirement in Assumption~\ref{as:moment} and the basic kernel conditions in Assumption~\ref{as:kernel} are standard in the literature \citep[e.g.,][]{zheng1996joe,LiWang1998joe,LavergnePatilea2008joe}.
In the proof, we use the stronger sub-Gaussianity conditions in Assumption~\ref{as:moment} to control the effect of nuisance parameter estimation.
The bandwidth condition in Assumption~\ref{as:kernel}$(iii)$ is weaker than those imposed by \cite{LavergnePatilea2008joe} and \cite{Shaikh_etal2009joe}, who also consider local smoothing tests with parameter-dependent conditioning variables.
The root-$n$ consistency requirement in Assumption~\ref{as:first} is also standard in the literature \citep[e.g.,][]{LiWang1998joe,Shaikh_etal2009joe}.
In our setting, this requirement extends to the estimator of the parameter entering the pseudo-outcome.
Assumption~\ref{as:single_direction} imposes technical conditions similar to those in Assumption~D of \cite{LavergnePatilea2008joe}.
Since we consider multiple projection directions simultaneously, we additionally impose Assumption~\ref{as:cross_direction}.
Finally, Assumption~\ref{as:gdupdate} is used to establish that the updated directions remain close to their initial values under the null hypothesis.
The global boundedness requirements on the basis functions and their derivatives in Assumption~\ref{as:gdupdate}$(i)$ can be relaxed if $X$ has bounded support.
Under these assumptions, the following proposition characterizes the asymptotic null distribution of the proposed test statistic.

\begin{proposition}\label{prop:null}
    Suppose that Assumptions~\ref{as:moment}, \ref{as:kernel}, \ref{as:first}, \ref{as:single_direction}, \ref{as:cross_direction}, and \ref{as:gdupdate} hold.
    Then, under the null hypothesis, $T_n$ converges in distribution to $\max_{1 \le \ell \le L} |\mathcal{Z}_{\ell}|$, where $(\mathcal{Z}_1, \dots, \mathcal{Z}_{L})$ has the $L$-variate standard normal distribution.
\end{proposition}
Interestingly, the proof of Proposition~\ref{prop:null} shows that the $L$ direction-specific statistics 
\[I_n(\beta_{1}^{(K)}), \dots, I_n(\beta_{L}^{(K)})\] 
are asymptotically independent under the null hypothesis.
The joint density condition in Assumption~\ref{as:cross_direction} plays a key role in establishing this asymptotic independence, which leads to the particularly simple limiting distribution in Proposition~\ref{prop:null}.
A similar asymptotic independence result is established by \cite{TanLiuPengZhu2025arxiv}.
Although the asymptotic critical value can be obtained in closed form, the asymptotic approximation may be inaccurate in finite samples.
We therefore recommend the wild bootstrap described in Section~\ref{sec:method:bootstrap}.

\subsection{Bootstrap validity}\label{sec:theory:bootstrap}
This subsection establishes the validity of the wild bootstrap introduced in Section~\ref{sec:method:bootstrap}.
Throughout, let $\mathbb{P}^*$ denote probability conditional on the original sample $\{ W_i \}_{i=1}^n$.
For a generic bootstrap replication, we suppress the index $b$ and write $\xi_i$, $T_n^*$, $\hat{\theta}^*$, and $\hat U_i^*$.
In addition to the assumptions of Proposition~\ref{prop:null}, we impose the following conditions for bootstrap validity.

\begin{assumption}[Multiplier weights]\label{as:bootstrap_weights}
    $(i)$ The weights $\{ \xi_i \}_{i=1}^n$ are independent and identically distributed and are independent of the original sample $\{ W_i \}_{i=1}^n$;
    $(ii)$ $\xi_i$ is a bounded random variable satisfying $\mathbb{E}[\xi_i] = 0$ and $\mathbb{E}[\xi_i^2] = 1$.
\end{assumption}

\begin{assumption}[Bootstrap regression estimation]\label{as:bootstrap_estimation}
    The bootstrap regression estimate satisfies $\hat{\theta}^* - \theta_0 = O_{p} (n^{-1/2})$ under the joint distribution of the original data and the multipliers.
\end{assumption}

The boundedness condition on the multiplier weights in Assumption~\ref{as:bootstrap_weights} is imposed to simplify the proof.
Mammen's two-point distribution, introduced in Section~\ref{sec:method:bootstrap} and used throughout our simulation study and real data analysis, satisfies this condition.
Regarding Assumption~\ref{as:bootstrap_estimation}, note that $\hat{\theta}^*$ is the least-squares estimator obtained by fitting $\mu(X_i; \theta)$ to the bootstrap outcomes $\mu(X_i; \hat{\theta}) + \xi_i \hat{U}_i$.
Since the required convergence rate is with respect to the joint distribution of the original data and the multipliers, this assumption can be verified using standard least-squares arguments under suitable regularity conditions.
The following proposition then establishes the asymptotic validity of the bootstrap.

\begin{proposition}\label{prop:bootstrap}
    Suppose the assumptions of Proposition~\ref{prop:null} and Assumptions~\ref{as:bootstrap_weights} and \ref{as:bootstrap_estimation} hold.
    Then, under the null hypothesis,
    \begin{equation}
        \sup_{t \in \mathbb{R}} \left| \mathbb{P}^* (T_n^* \le t) - \mathbb{P}(T_n \le t) \right| \to_p 0.
    \end{equation}
\end{proposition}

A similar bootstrap validity result is established by \cite{LiWang1998joe} for their test.
Our proof takes a different approach by first establishing unconditional weak convergence and then exploiting the Efron--Stein inequality to establish conditional weak convergence.

\section{Monte Carlo Simulation}\label{sec:simulation}
In this section, we examine the finite-sample performance of the proposed test.
We first compare its size and power with those of existing tests.
We then provide some guidance on choosing the number of gradient descent updates $K$.

We consider the RCT setting described in Section~\ref{sec:method:cate} and examine the size and power of tests for treatment effect heterogeneity.
Specifically, in each replication, we generate a random sample $\{(X_i, R_i, A_i)\}_{i=1}^n$, where $X_i = (X_{1, i}, X_{2, i}, X_{3, i})^\top$.
We generate $X_{1, i}$ and $X_{2, i}$ from the uniform distribution on $(0,1)$ and $X_{3, i}$ and the treatment indicator $A_i$ from the Bernoulli distribution with success probability $0.5$.
All four variables are mutually independent.
We then generate $R_i$ as
\begin{equation}\label{simulation:dgp}
    R_i = X_{1, i} + X_{2, i} + X_{3, i} + X_{1, i} X_{2, i} + A_i \{ 0.3 + \delta(X_i)\} + \varepsilon_i,
\end{equation}
where $\varepsilon_i$ follows the standard normal distribution and is independent of $(X_i, A_i)$.
The function $\delta(X_i)$ governs the shape of the CATE and is specified below for each simulation setting.
The number and types of covariates in $X_i$ are chosen to resemble those in the real-data application in Section~\ref{sec:application}.
Throughout this section, we set the nominal significance level to 0.05.

We implement the proposed test using the pseudo-outcome constructed as in Section~\ref{sec:method:cate}.
To reduce the sensitivity of the gradient updates to the scales of the variables, we standardize the pseudo-outcome and each of the three covariates to have sample mean zero and unit sample variance.
A similar standardization is discussed in \cite{LavergnePatilea2008joe}.
For the initial projection directions, we set
\begin{equation}
    \beta^{(0)}_1 = (1, 0, 0)^\top, \quad
    \beta^{(0)}_2 = (0, 1, 0)^\top, \quad
    \beta^{(0)}_3 = \frac{1}{\sqrt{6}} (1, 1, 2)^\top.
\end{equation}
These directions are chosen to facilitate the detection of signals associated with each of the three covariates through gradient updates.
Since the third covariate is discrete, we choose $\beta^{(0)}_3$ so that the resulting projection is continuously distributed while placing greater weight on $X_{3, i}$.
All three initial directions have unit length.
We use the quadratic polynomial basis $(q_1(t), q_2(t), q_3(t)) = (1, t, t^2)$ to accommodate some nonlinearity while keeping the approximation parsimonious given the moderate sample size.
We set the number of gradient descent updates to $K=5$.
For the local smoothing test, we use the standard Gaussian kernel and set the bandwidth to $h = 1.5n^{-2/9}$, following \cite{LavergnePatilea2008joe}.
Finally, we obtain the critical value using the wild bootstrap described in Section~\ref{sec:method:bootstrap} with the bootstrap sample size $B=2{,}000$.

We compare the proposed test with three existing tests.
All three use the same pseudo-outcome and $B=2{,}000$ bootstrap replications to obtain critical values, and their implementations largely follow the original papers.
The first two are the projection-based specification tests of \cite{LavergnePatilea2008joe} (LP) and \cite{Xia2009bmka} (Xia).
For LP, we use the same kernel and bandwidth as for the proposed test and set the favored direction to $\beta_0 = (1, 1, 1)^{\top}/\sqrt{3}$, as suggested in the original paper.
We consider three multipliers for the $L_0$ penalty, $a \in \{1, 2, 4\}$, as in their simulation study.
The third is the supremum-type test of \cite{Dukes_etal2026jasa} (DSBH), specifically designed to test for treatment effect heterogeneity.
We adopt the same class of linear threshold functions and grid specification as in their simulation study.

We first examine the size properties of the tests by setting $\delta(X_i) = 0$ in \eqref{simulation:dgp}.
We consider three sample sizes, $n \in \{150, 500, 1000\}$, to assess whether the proposed test controls size reasonably well at moderate sample sizes and whether its size accuracy improves as the sample size increases.
The smallest sample size, $n = 150$, closely approximates the sample size in the real-data application in Section~\ref{sec:application}.
We conduct 5{,}000 Monte Carlo replications for each sample size.
As Table~\ref{tab:size} shows, all the tests, including the proposed test, control size reasonably well even at the smallest sample size, $n=150$.

\begin{table}[htbp]
\centering
\caption{Empirical rejection frequencies under the null hypothesis at the 5\% nominal level (Monte Carlo standard errors in parentheses)}
\label{tab:size}
\begin{tabular}{lccc}
\hline
Method & $n=150$ & $n=500$ & $n=1000$ \\
\hline
Proposed test & 0.0550 (0.0032) & 0.0546 (0.0032) & 0.0512 (0.0031) \\
LP ($a=1$) & 0.0562 (0.0033) & 0.0546 (0.0032) & 0.0512 (0.0031) \\
LP ($a=2$) & 0.0506 (0.0031) & 0.0546 (0.0032) & 0.0506 (0.0031) \\
LP ($a=4$) & 0.0500 (0.0031) & 0.0544 (0.0032) & 0.0506 (0.0031) \\
Xia & 0.0568 (0.0033) & 0.0542 (0.0032) & 0.0526 (0.0032) \\
DSBH & 0.0602 (0.0034) & 0.0540 (0.0032) & 0.0550 (0.0032) \\
\hline
\end{tabular}
\end{table}

\begin{figure}[!htbp]
\centering
\includegraphics[width=\textwidth]{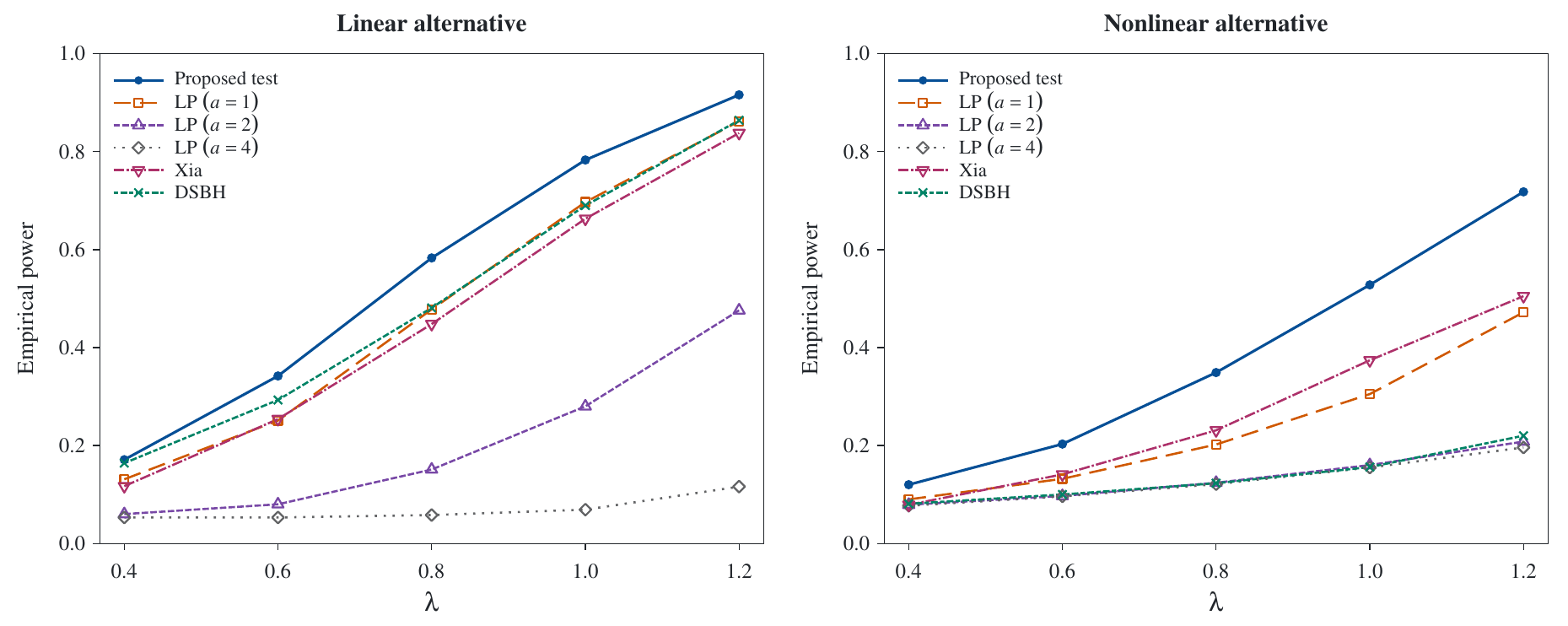}
\caption{Empirical power as a function of $\lambda$ under the linear and nonlinear alternatives at the 5\% nominal level ($n=150$).}
\label{fig:power}
\end{figure}

To assess power, we fix the sample size at $n=150$ and consider the following two specifications of $\delta(X_i)$ in \eqref{simulation:dgp}.
\begin{equation}
    \begin{split}
        \text{(linear)} \quad &\delta(X_i) = \lambda (X_{1,i} + X_{2,i} - X_{3,i} - 0.5), \qquad \lambda \in \{0.4, 0.6, 0.8, 1.0, 1.2\}, \\
        \text{(nonlinear)} \quad &\delta(X_i) = \lambda \left\{(2X_{1,i}-1)(1-2X_{3,i}) + \frac{\cos(2\pi X_{2,i})}{\sqrt{6}}\right\}, \qquad \lambda \in \{0.4, 0.6, 0.8, 1.0, 1.2\}.
    \end{split}
\end{equation}
Under both alternatives, the ATE remains fixed at $0.3$, and the variance of the CATE is $5\lambda^2/12$, ensuring that the degree of treatment effect heterogeneity is comparable across the two specifications.
The linear specification represents a simple alternative in which $\delta(X_i)$ depends on $X_i$ through a single index, whereas the nonlinear specification incorporates an interaction between $X_{1,i}$ and $X_{3,i}$ and a U-shaped relationship with $X_{2,i}$, precluding a single-index representation.
We conduct 1{,}000 Monte Carlo replications for each specification and each value of $\lambda$.
All other implementation details remain the same as under the null hypothesis.
Figure~\ref{fig:power} shows how the empirical power of each test varies with $\lambda$.
The proposed test achieves the highest empirical power across all values of $\lambda$ considered under both alternatives, with a more pronounced advantage under the nonlinear alternative.
The empirical power of LP is sensitive to the choice of the penalty multiplier $a$, with smaller values yielding substantially higher power under both alternatives.
Even with the most favorable of the three choices of $a$, LP is outperformed by the proposed test.

Finally, we briefly investigate the choice of the number of gradient descent updates $K$.
Specifically, we examine how the empirical rejection frequencies vary with $K \in \{0, 1, 3, 5, 10\}$ under the null hypothesis and the two alternatives considered above.
In particular, $K=0$ corresponds to using the initial projection directions without updating them and thus serves as a benchmark for assessing the contribution of the gradient updates.
We retain the same simulation settings but restrict attention to $n=150$ under both the null and the alternatives.
Table~\ref{tab:size_k} summarizes the empirical size.
Although the empirical size increases slightly with $K$, it remains reasonably close to the nominal level even at $K=10$.
Regarding empirical power, Table~\ref{tab:power_k} shows that the gradient updates yield substantial gains up to $K=3$ or $K=5$, beyond which power increases only modestly or even declines slightly.
Although the evidence is limited to the settings considered here, these results suggest that a modest number of updates, such as $K=3$ or $K=5$, may suffice to realize most of the power gains.

\begin{table}[htbp]
\centering
\caption{Empirical rejection frequencies under the null hypothesis at the 5\% nominal level for different $K$ with $n=150$ (Monte Carlo standard errors in parentheses)}
\label{tab:size_k}
\small
\begin{tabular}{lccccc}
\hline
Method & $K=0$ & $K=1$ & $K=3$ & $K=5$ & $K=10$ \\
\hline
Proposed test & 0.0520 (0.0031) & 0.0534 (0.0032) & 0.0542 (0.0032) & 0.0550 (0.0032) & 0.0560 (0.0033) \\
\hline
\end{tabular}
\end{table}

\begin{table}[htbp]
\centering
\caption{Empirical power of the proposed test at the 5\% nominal level for different $K$ ($n=150$)}
\label{tab:power_k}
\begin{tabular}{lcccccc}
\hline
Specification & $\lambda$ & $K=0$ & $K=1$ & $K=3$ & $K=5$ & $K=10$ \\
\hline
Linear & 0.4 & 0.117 & 0.133 & 0.152 & 0.171 & 0.171 \\
          & 0.6 & 0.221 & 0.257 & 0.303 & 0.342 & 0.369 \\
          & 0.8 & 0.373 & 0.439 & 0.536 & 0.583 & 0.604 \\
          & 1.0 & 0.526 & 0.639 & 0.743 & 0.783 & 0.809 \\
          & 1.2 & 0.708 & 0.821 & 0.894 & 0.916 & 0.926 \\
\hline
Nonlinear & 0.4 & 0.075 & 0.098 & 0.112 & 0.120 & 0.117 \\
          & 0.6 & 0.119 & 0.161 & 0.198 & 0.203 & 0.202 \\
          & 0.8 & 0.187 & 0.252 & 0.331 & 0.349 & 0.341 \\
          & 1.0 & 0.273 & 0.407 & 0.538 & 0.528 & 0.518 \\
          & 1.2 & 0.372 & 0.610 & 0.741 & 0.718 & 0.709 \\
\hline
\end{tabular}
\end{table}

\section{Application to Breast Cancer Recovery Project}\label{sec:application}
This section illustrates the proposed test using data from the Breast Cancer Recovery Project (BCRP), a randomized trial that evaluated the effects of psychosocial interventions on depressive symptoms among younger women with early-stage breast cancer.
The data are publicly available in the R package \texttt{quint} \citep{Scheier2007clinical}.
Previous studies have examined whether the effects of the BCRP interventions vary with patients’ baseline characteristics \citep{Scheier2007clinical,Dusseldorp2014statmed}.
We revisit the analysis by \cite{Dusseldorp2014statmed}.
Using a tree-based method, they examine how the relative effectiveness of the nutrition and education interventions varies with baseline patient characteristics.
Although their tree identifies three potential moderators (dispositional optimism, negative social interaction, and treatment extensiveness), the authors do not formally test the null hypothesis that the treatment effect is constant across these characteristics.
We apply the proposed test to this hypothesis.

Following \cite{Dusseldorp2014statmed}, we restrict the analysis to the 148 patients in the nutrition and education arms with complete data on the variables used in the analysis.
Let $R_i$ denote the reduction in depressive symptoms, calculated as the baseline CES-D score minus the nine-month follow-up score.
Thus, positive values of $R_i$ indicate improvement.
Let $A_i=1$ for patients assigned to the nutrition intervention and $A_i=0$ for those assigned to the education intervention.
Let $X_i$ contain the three baseline characteristics mentioned above (dispositional optimism, negative social interaction, and treatment extensiveness).
We treat dispositional optimism and negative social interaction as continuous covariates. 
Treatment extensiveness is measured on a four-level ordered scale.
Table~\ref{tab:bcrp_summary} summarizes these variables.
We use the procedure in Section~\ref{sec:method:cate} to test for heterogeneity in the effect of nutrition relative to education.

Using the same implementation as in Section~\ref{sec:simulation}, we obtain a bootstrap $p$-value of 0.0395 and reject the null hypothesis of a constant treatment effect at the 5\% level.
This result is consistent with the finding of \cite{Dusseldorp2014statmed} that the relative effectiveness of the nutrition and education interventions varies with baseline patient characteristics.

\begin{table}[htbp]
\centering
\caption{Summary statistics for the BCRP analysis sample ($n=148$)}
\label{tab:bcrp_summary}
\begin{tabular}{lrrrrr}
\hline
Variable & Mean & Std.\ Dev. & Min & Median & Max \\
\hline
Reduction in CES-D score & 1.56 & 5.36 & $-12$ & 1 & 18 \\
Nutrition intervention (0/1) & 0.527 & 0.501 & 0 & 1 & 1 \\
Dispositional optimism & 16.91 & 3.45 & 6 & 17 & 24 \\
Negative social interaction & 7.74 & 2.33 & 5 & 8 & 16 \\
Treatment extensiveness index & $-0.01$ & 1.11 & $-1.77$ & 0.26 & 2.59 \\
\hline
\end{tabular}
\end{table}
\clearpage
\appendix
\section*{Appendix}
This appendix consists of two parts.
Part~\ref{app:proofs} contains the proofs of the propositions in the main text.
Part~\ref{app:supporting_lemmas} collects the technical lemmas used in these proofs.

Throughout this appendix, we use the following notation.
For $\beta \in \mbb{R}^p$, let 
\[
    K_{ij}(\beta; h) = K\left( \frac{X_i^{\top}\beta - X_j^{\top}\beta}{h} \right),
\]
and $U_i = U_i(\gamma_0, \theta_0)$.
For two real sequences $\{ a_n \}_{n \in \mbb{N}}$ and $\{ b_n \}_{n \in \mbb{N}}$, the notation $a_n \lesssim b_n$ means that there exists a finite constant $\mc{C}$ independent of $n$ such that $a_n \le \mc{C} b_n$ for all $n \in \mbb{N}$.
For two real constants $a$ and $b$, $a \lor b = \max(a, b)$ and $a \land b = \min(a, b)$.
We abbreviate the double sum $\sum_{i = 1}^n \sum_{j = 1, i \ne j}^n$ to $\sum_{i \ne j}$.
For a probability measure $Q$, let $\| f \|_{Q,2} := (\int f^2 dQ)^{1/2}$.
Let $N(\mathcal{F}, \| \cdot \|_{Q,2}, \varepsilon)$ denote the $\varepsilon$-covering number of $\mathcal{F}$ with respect to $\| \cdot \|_{Q,2}$.
Throughout, $\sup_Q$ is taken over all finitely supported probability measures on the relevant sample space.

\section{Proofs}\label{app:proofs}

\begin{proof}[Proof of Proposition~\ref{prop:null}]
    Fix $\ell = 1, \dots, L$ and let $\beta^{(0)}$ and $\beta^{(K)}$ denote the initial direction $\beta^{(0)}_{\ell}$ and the direction $\beta^{(K)}_{\ell}$ after the $K$-th update, respectively.
    We first show that $I_n(\beta^{(K)})$ weakly converges to some distribution.
    Recall that $I_n(\beta^{(K)}) = nh^{1/2} V_n(\beta^{(K)})/\sqrt{\hat{\Sigma}_n(\beta^{(K)})}$.

    We first evaluate the numerator $n h^{1/2} V_n (\beta^{(K)})$.
    For $\beta \in \mathbb{R}^p $, define 
    \begin{equation}
        V_n^0(\beta) = \frac{1}{n (n-1)} \sum_{i \ne j} U_i U_j h^{-1} K_{ij}(\beta; h).
    \end{equation}

    We show that $nh^{1/2} \{ V_n(\beta^{(K)}) - V^0_n(\beta^{(K)})\} = o_p(1)$.
    By Lemma~\ref{lem:rate_beta} and Assumption~\ref{as:kernel}$(iii)$, there exists a sequence $r_n$ converging to zero such that $\mathbb{P}(\beta^{(K)} \in B_n) \to 1$,
    where $B_n := \{ \beta : \| \beta - \beta^{(0)} \| \le r_n h^{3/2} \}.$
    Hence, it suffices to show that
    \begin{equation}
        \sup_{\beta \in B_n} | n h^{1/2} \{ V_n (\beta) - V^0_n(\beta) \} | = o_p(1). \label{proof:prop:null:sup_conv}
    \end{equation}
    Write $\hat{\lambda} = (\hat{\gamma}^{\top}, \hat{\theta}^{\top})^{\top}$ and $\lambda_0 = (\gamma^{\top}_0, \theta^{\top}_0)^{\top}$.
    By Taylor's theorem,
    \begin{equation}
        U_i (\hat{\gamma}, \hat{\theta}) = U_i + \dot{U}_i^{\top} (\hat{\lambda} - \lambda_0) + \frac{1}{2} (\hat{\lambda} - \lambda_0)^{\top} \nabla_{\lambda^2} U_i(\bar{\gamma}_i, \bar{\theta}_i) (\hat{\lambda} - \lambda_0), \label{proof:prop:null:taylor}
    \end{equation}
    where $\dot{U}_i = \nabla_{\lambda} U_i(\gamma_0, \theta_0)$ and $\bar{\gamma}_i$ and $\bar{\theta}_i$ lie on the paths between $\hat{\gamma}$ and $\gamma_0$, and between $\hat{\theta}$ and $\theta_0$, respectively.
    The convergence \eqref{proof:prop:null:sup_conv} follows from Lemmas~\ref{lem:first_order_mixed} and \ref{lem:common_envelope_bound}, together with Assumptions~\ref{as:moment}$(iv)$ and \ref{as:first}.

    We then show that $nh^{1/2} \{ V_n^0 (\beta^{(K)}) - V_n^0(\beta^{(0)}) \} = o_p(1)$. It is enough to show that
    $\sup_{\beta \in B_n} | \mathbb{U}_n (\beta)| = o_p(n^{-1})$, where
    \begin{equation}
        \mathbb{U}_n (\beta) = \frac{1}{n (n-1)} \sum_{i \ne j} U_i U_j h^{-1/2} \{ K_{ij} (\beta; h) - K_{ij}(\beta^{(0)}; h) \}
    \end{equation}
    is the completely degenerate $U$-process of two variables.
    We apply the local maximal inequality \citep[Corollary 5.3 of][]{ChenKato2020ptrf} to the expectation of the supremum.
    Consider a class of functions:
    \begin{equation}
        \mathcal{G}_n := \left\{ (U_i, X_i, U_j, X_j) \mapsto U_i U_j h^{-1/2} \{ K_{ij} (\beta; h) - K_{ij}(\beta^{(0)}; h) \} : \beta \in B_n \right\}.
    \end{equation}
    By Assumption~\ref{as:kernel}$(ii)$, there exists a finite positive constant $\mathcal{C}$ such that
    $G_n := \mathcal{C} |U_i U_j| \| X_i - X_j \| r_n$ is a valid envelope function for $\mathcal{G}_n$.
    We bound the uniform entropy number of $\mathcal{G}_n$.
    Observe that, for any $\beta, \beta' \in B_n$,
    \begin{equation}
        |U_i U_j h^{-1/2} \{ K_{ij} (\beta; h) - K_{ij}(\beta^{(0)}; h) \} - U_i U_j h^{-1/2} \{ K_{ij} (\beta'; h) - K_{ij}(\beta^{(0)}; h) \}| \le r_n^{-1} h^{-3/2} G_n \| \beta - \beta' \|.
    \end{equation}
    By Lemma 26 of \cite{Kato2019empirical}, we have the bound:
    \begin{equation}
        \sup_{Q} N(\mathcal{G}_n, \| \cdot \|_{Q, 2}, \varepsilon r_n^{-1} h^{-3/2} \| G_n \|_{Q, 2}) \le \left( 1 + \frac{8 r_n h^{3/2}}{\varepsilon} \right)^p, \ \text{for} \ \varepsilon > 0
    \end{equation}
    Scaling $\varepsilon$, we obtain
    \begin{equation}
        \sup_{Q} N(\mathcal{G}_n, \| \cdot \|_{Q, 2}, \varepsilon \| G_n \|_{Q, 2}) \le \left(\frac{9}{\varepsilon} \right)^p, \ \text{for} \ 0 < \varepsilon < 1.
    \end{equation}
    Subsequently, observe that $\sqrt{\mathbb{E}[G_n^2]} = \mathcal{C} r_n \sqrt{\mathbb{E}[|U_i U_j|^2 \| X_i - X_j \|^2]}$, where the expectation term is finite by H\"older's inequality in conjunction with Assumptions~\ref{as:moment}$(i)$ and $(iii)$.
    By the same reasoning, we have the following bound for the maximum of the envelope functions:
    \begin{equation}
        \mathbb{E} \left[ \max_{1 \le i \le \lfloor n/2 \rfloor} \mathcal{C}^2 |U_{2i - 1} U_{2i}|^2 \| X_{2i - 1} - X_{2i} \|^2 r_n^2 \right]^{1/2} \lesssim r_n \sqrt{n}.
    \end{equation}
    Consequently, applying Corollary 5.3 of \cite{ChenKato2020ptrf} yields the bound
    \begin{equation}
        n \mathbb{E} \left[ \sup_{\beta \in B_n} |\mathbb{U}_n(\beta)| \right] \lesssim r_n.
    \end{equation}
    By Markov's inequality, $\sup_{\beta \in B_n} | \mathbb{U}_n (\beta)| = o_p(n^{-1})$ follows.
    Therefore, we obtain that $nh^{1/2} V_n (\beta^{(K)}) = nh^{1/2} V_n^0 (\beta^{(0)}) + o_p(1)$.

    Subsequently, we show the weak convergence of the vector $(nh^{1/2} V_n(\beta^{(K)}_1), \dots, n h^{1/2} V_n (\beta^{(K)}_L))$.
    By the proven result $nh^{1/2} V_n (\beta^{(K)}_{\ell}) = nh^{1/2} V_n^0 (\beta^{(0)}_{\ell}) + o_p(1)$ for $\ell = 1, \dots, L$, it suffices to establish the weak convergence of 
    $(nh^{1/2} V_n^0(\beta^{(0)}_1), \dots, n h^{1/2} V_n^0 (\beta^{(0)}_L))$.
    We apply the Cram\'er--Wold device. Namely, for fixed non-zero $a = (a_1, \dots, a_L)^{\top} \in \mathbb{R}^L$, we consider the weak convergence of $n h^{1/2} V_{n, a}^0$, where
    \begin{equation}
        V^0_{n, a} := \frac{1}{n (n-1)} \sum_{i \ne j} U_i U_j h^{-1} \sum_{\ell = 1}^L a_{\ell} K_{ij} (\beta^{(0)}_{\ell}; h). 
    \end{equation}
    Following the proof of Lemma 3.3a of \cite{zheng1996joe}, we check conditions of Theorem 1 of \cite{Hall1984jma} for the asymptotic normality of $n h^{1/2} V_{n, a}^0$.
    Write
    \begin{equation}
        H_n(W_i, W_j) := U_i U_j h^{-1} \sum_{\ell = 1}^L a_{\ell} K_{ij} (\beta_{\ell}^{(0)}; h).
    \end{equation}
    First, $H_n(\cdot, \cdot)$ is symmetric in its arguments by Assumption~\ref{as:kernel}$(i)$.
    Second, by a similar argument to the proof of Lemma 3.3a of \cite{zheng1996joe}, it holds that $\mathbb{E}[H_n(W_1, W_2)|W_1] = 0$.
    Third, it follows from Assumptions~\ref{as:kernel}$(i)$ and \ref{as:moment}$(iii)$ that $\mathbb{E}[H_n(W_1, W_2)^2] < \infty$.
    Fourth, we show the convergence of $2 h \mathbb{E}[H_n(W_i, W_j)^2].$ Observe that 
    \begin{equation}\label{proof:prop:null:joint_sum}
        \begin{split}
        2 h \mathbb{E}[H_n(W_i, W_j)^2] = \ &\sum_{\ell = 1}^L a_{\ell}^2 2 h \mathbb{E} \left[ \left\{ U_i U_j h^{-1} K_{ij} (\beta^{(0)}_{\ell}; h) \right\}^2 \right] \\
        &+ \sum_{\ell = 1}^L \sum_{m = 1, m \neq \ell}^L a_{\ell} a_m 2 h 
        \mathbb{E} \left[ \{ U_i U_j h^{-1} \}^2 K_{ij}(\beta_{\ell}^{(0)}; h) K_{ij} (\beta_m^{(0)}; h) \right].
        \end{split}
    \end{equation}
    Using Assumptions~\ref{as:single_direction}$(ii)$, $(iii)$, and $(iv)$, and \ref{as:kernel}$(i)$, a similar argument to the proof of Proposition 1$(a)$ of \cite{LiWang1998joe} gives that
    \begin{equation}\label{proof:prop:null:convergence_expectation}
        \sum_{\ell = 1}^L a_{\ell}^2 2 h \mathbb{E} \left[ \left\{ U_i U_j h^{-1} K_{ij} (\beta^{(0)}_{\ell}; h) \right\}^2 \right]
        \to \sum_{\ell=1}^L a_{\ell}^2 2 \mathbb{E}\left[ f_{X^{\top}\beta^{(0)}_{\ell}} (X^{\top} \beta^{(0)}_{\ell}) \sigma^4_{\ell} (X^{\top} \beta^{(0)}_{\ell}) \right] \int^{\infty}_{-\infty} K^2(z) dz.
    \end{equation}
    For the second sum on the right side of \eqref{proof:prop:null:joint_sum}, by Assumptions~\ref{as:cross_direction}$(i)$ and $(ii)$ and the change of variables,
    \begin{equation}
        \begin{split}
        &\mathbb{E} \left[ \{ U_i U_j h^{-1} \}^2 K_{ij}(\beta^{(0)}_{\ell}; h) K_{ij} (\beta^{(0)}_m; h) \right] \\
        = \ &\int \sigma_{\ell, m}^2 (hu_1 + s_1, hu_2 + s_2) \sigma^2_{\ell, m} (s_1, s_2) K(u_1) K(u_2) f_{\ell, m}(h u_1 + s_1, h u_2 + s_2) f_{\ell, m} (s_1, s_2) d u_1 d u_2 d s_1 d s_2.
        \end{split}
    \end{equation}
    It follows from Assumptions~\ref{as:kernel}$(i)$ and \ref{as:cross_direction}$(i)$ and $(ii)$ that the above term is bounded uniformly in $h$.
    Consequently, the second sum on the right side of \eqref{proof:prop:null:joint_sum} converges to zero and
    \begin{equation}
        2 h \mathbb{E}[H_n(W_i, W_j)^2] \to \sum_{\ell=1}^L a_{\ell}^2 2 \mathbb{E}\left[ f_{X^{\top}\beta^{(0)}_{\ell}} (X^{\top}\beta^{(0)}_{\ell}) \sigma^4_{\ell} (X^{\top}\beta^{(0)}_{\ell}) \right] \int^{\infty}_{-\infty} K^2(z) dz.
    \end{equation}
    Fifth, for $i \ne k$ and $j \ne k$, define
    \begin{equation}
        \widetilde{G}_n(W_i, W_j) = \mathbb{E}[H_n(W_k, W_i) H_n(W_k, W_j) \mid W_i, W_j].
    \end{equation}
    We show that 
    \begin{equation}
        \frac{ \mathbb{E}[\widetilde{G}_n^2 (W_i, W_j)] + n^{-1} \mathbb{E} [H^4_n(W_i, W_j)]}{ \left\{ \mathbb{E} [H^2_n(W_i, W_j)] \right\}^2 } \to 0. \label{proof:prop:null:convergence_ratio}
    \end{equation}
    We can evaluate $\mathbb{E}[\widetilde{G}_n^2(W_i, W_j)]$ as
    \begin{equation}
        \begin{split}
        \mathbb{E}[\widetilde{G}_n^2(W_i, W_j)] \lesssim \
        &\sum_{\ell = 1}^L a_{\ell}^4 h^{-4} \mathbb{E} \left[ \mathbb{E} \left[U_k^2 U_i U_j  K_{ki}(\beta^{(0)}_{\ell}; h) K_{kj}(\beta^{(0)}_{\ell}; h) \mid W_i, W_j\right]^2 \right] \\
        &+ \sum_{\ell = 1}^L \sum_{m \ne \ell}^L a_{\ell}^2 a_m^2 h^{-4}
        \mathbb{E} \left[ \mathbb{E} \left[ U_k^2 U_i U_j K_{ki} (\beta^{(0)}_{\ell}; h) K_{kj} (\beta^{(0)}_{m}; h) \mid W_i, W_j \right]^2 \right].
        \end{split}
    \end{equation}
    By a similar argument to the proof of Lemma 3.3a of \cite{zheng1996joe} in conjunction with Assumptions~\ref{as:kernel}$(i)$, and \ref{as:single_direction}$(ii)$, $(iii)$, and $(iv)$,
    the first sum on the right side is $O(h^{-1})$.
    For the second sum, observe that, with the change of variables,
    \begin{equation}
        \begin{split}
            &h^{-4}\mathbb{E} \left[ \mathbb{E} \left[ U_k^2 U_i U_j K_{ki} (\beta^{(0)}_{\ell}; h) K_{kj} (\beta^{(0)}_m; h) \mid W_i, W_j \right]^2 \right] \\
            = \ & \mathbb{E}\left[U_i^2 U_j^2 \left\{ \int \sigma_{\ell, m}^2(hx_1 + X_i^{\top} \beta^{(0)}_{\ell}, hx_2 + X_j^{\top} \beta^{(0)}_m) K(x_1) K(x_2) f_{\ell, m}(hx_1 + X_i^{\top} \beta^{(0)}_{\ell}, hx_2 + X_j^{\top} \beta^{(0)}_m) dx_1 dx_2\right\}^2 \right]
        \end{split}
    \end{equation}
    By Assumptions~\ref{as:moment}$(iii)$, \ref{as:kernel}$(i)$, and \ref{as:cross_direction}$(i)$ and $(ii)$, the last term is bounded uniformly in $h$.
    As a result, $\mathbb{E} [\widetilde{G}_n^2(W_i, W_j)] = O(h^{-1})$ follows.
    For $n^{-1} \mathbb{E}[H_n^4(W_i, W_j)]$ in \eqref{proof:prop:null:convergence_ratio}, observe that
    \begin{equation}
        \mathbb{E}[H_n^4 (W_i, W_j)] = \sum_{\ell_1 = 1}^L \dots \sum_{\ell_4 = 1}^L a_{\ell_1} a_{\ell_2} a_{\ell_3} a_{\ell_4} 
        h^{-4} \mathbb{E}\left[U_i^4 U_j^4 K_{ij}(\beta^{(0)}_{\ell_1}; h) K_{ij}(\beta^{(0)}_{\ell_2}; h) K_{ij}(\beta^{(0)}_{\ell_3}; h) K_{ij}(\beta^{(0)}_{\ell_4}; h)\right]. \label{proof:prop:null:H4}
    \end{equation}
    For any combination $\ell_1, \ell_2, \ell_3, \ell_4$, by Assumption~\ref{as:kernel}$(i)$,
    \begin{equation}\label{prop:null:proof:fourth_moment}
        h^{-4}\mathbb{E}\left[U_i^4 U_j^4 K_{ij}(\beta^{(0)}_{\ell_1}; h) K_{ij}(\beta^{(0)}_{\ell_2}; h) K_{ij}(\beta^{(0)}_{\ell_3}; h) K_{ij}(\beta^{(0)}_{\ell_4}; h)\right] \lesssim
        h^{-4}\mathbb{E} \left[ U_i^4 U_j^4 K_{ij}(\beta^{(0)}_{\ell_1}; h) \right]
    \end{equation}
    By a similar argument to the proof of Lemma 3.3a of \cite{zheng1996joe} in conjunction with Assumptions~\ref{as:kernel}$(i)$ and \ref{as:single_direction}$(ii)$ and $(v)$,
    the last term can be evaluated as $O(h^{-3})$.
    It follows that $n^{-1} \mathbb{E}[H_n^4(W_i, W_j)] = n^{-1} O(h^{-3})$.
    Finally, for $\{ \mathbb{E}[H_n^2(W_i, W_j)] \}^2$, note that $h \mathbb{E}[H_n(W_i, W_j)^2] = \mathcal{C} + o(1)$ for some positive constant $\mathcal{C}$ by an argument for \eqref{proof:prop:null:joint_sum}.
    Hence, $\{ \mathbb{E}[H_n(W_i, W_j)^2] \}^2 = h^{-2} (\mathcal{C}^2 + o(1))$ holds.
    Consequently, we can now write \eqref{proof:prop:null:convergence_ratio} as
    \begin{equation}
         \frac{ \mathbb{E}[\widetilde{G}_n^2 (W_i, W_j)] + n^{-1} \mathbb{E} [H^4_n(W_i, W_j)]}{ \left\{ \mathbb{E} [H^2_n(W_i, W_j)] \right\}^2 } = \frac{O(h^{-1}) + n^{-1} O(h^{-3})}{h^{-2} (\mathcal{C}^2 + o(1))},
    \end{equation}
    which goes to zero by Assumption~\ref{as:kernel}$(iii)$.
    As a result, the conditions of Theorem 1 of \cite{Hall1984jma} are satisfied, and we obtain
    $n h^{1/2}V^{0}_{n, a} \to_d N (0, \Sigma_a)$, where
    \begin{equation}
        \Sigma_a = \sum_{\ell = 1}^L a_{\ell}^2 2 \mathbb{E}\left[ f_{X^{\top}\beta^{(0)}_{\ell}} (X^{\top} \beta^{(0)}_{\ell}) \sigma^4_{\ell} (X^{\top} \beta^{(0)}_{\ell}) \right] \int^{\infty}_{-\infty} K^2(z) dz.
    \end{equation}
    By the Cram\'er--Wold device, 
    \begin{equation}
        (nh^{1/2} V_n^0(\beta^{(0)}_1), \dots, n h^{1/2} V_n^0 (\beta^{(0)}_L)) \to_d N(0, \Sigma),
    \end{equation}
    where $\Sigma$ is a diagonal matrix whose $\ell$-th diagonal element equals
    \begin{equation}
        2 \mathbb{E}\left[ f_{X^{\top}\beta^{(0)}_{\ell}} (X^{\top} \beta^{(0)}_{\ell}) \sigma^4_{\ell} (X^{\top}\beta^{(0)}_{\ell}) \right] \int^{\infty}_{-\infty} K^2(z) dz.
    \end{equation}

    We then consider the convergence in probability of the variance term $\hat{\Sigma}_n (\beta^{(K)}_{\ell})$ for $\ell = 1, \dots, L$.
    For any $\ell$, observe that
    \begin{equation}\label{proof:prop:null:Sigma}
        \begin{split}
        \hat{\Sigma}_n (\beta^{(K)}_{\ell}) = \ &\frac{2}{n(n-1)} \sum_{i \ne j} \left\{ U_i(\hat{\gamma}, \hat{\theta})^2 U_j(\hat{\gamma}, \hat{\theta})^2 - U_i^2 U_j^2 \right\} \frac{1}{h} K_{ij}^2 (\beta^{(K)}_{\ell}; h) \\
        &+ \frac{2}{n(n-1)} \sum_{i \ne j} U_i^2 U_j^2 \frac{1}{h} \left\{ K^2_{ij}(\beta^{(K)}_{\ell}; h) - K_{ij}^2 (\beta^{(0)}_{\ell}; h) \right\} \\
        &+ \frac{2}{n(n-1)} \sum_{i \ne j} U_i^2 U_j^2 \frac{1}{h} K_{ij}^2 (\beta^{(0)}_{\ell}; h).
        \end{split}
    \end{equation}
    We first show that the first two terms on the right side converge to zero in probability.
    For the first term, recall that we write $\hat{\lambda} = (\hat{\gamma}^{\top}, \hat{\theta}^{\top})^{\top}$ and $\lambda_0 = (\gamma_0^{\top}, \theta_0^{\top})^{\top}$.
    Define $\Delta_{\lambda} = \hat{\lambda} - \lambda_0$ and $e_i = U_i(\hat{\gamma}, \hat{\theta}) - U_i = \dot{U}_i^{\top} \Delta_{\lambda} + R_{i, n}$, 
    where the remainder term $R_{i, n}$ satisfies $|R_{i, n}| \lesssim \| \Delta_{\lambda} \|^2 M_i$ with probability approaching one by \eqref{proof:prop:null:taylor} and Assumption~\ref{as:moment}$(iv)$.
    Then, observe that $U_i (\hat{\gamma}, \hat{\theta})^2 - U_i^2 = 2 U_i e_i + e_i^2$ and, in particular,
    \begin{equation}
        U_i(\hat{\gamma}, \hat{\theta})^2 U_j(\hat{\gamma}, \hat{\theta})^2 - U_i^2 U_j^2 = (2 U_i e_i + e_i^2) U_j^2 + (2 U_j e_j + e_j^2) U_i^2 + (2 U_i e_i + e_i^2) (2 U_j e_j + e_j^2).
    \end{equation}
    Hence, by Assumptions~\ref{as:moment}$(iii)$ and $(iv)$, and \ref{as:first}, we can bound, with probability approaching one,
    \begin{equation}
        |U_i(\hat{\gamma}, \hat{\theta})^2 U_j(\hat{\gamma}, \hat{\theta})^2 - U_i^2 U_j^2| \lesssim M_{ij, 1} \| \Delta_{\lambda} \| + M_{ij, 2} \| \Delta_{\lambda} \|^2,
    \end{equation}
    where $M_{ij, 1}$ and $M_{ij, 2}$ are positive random variables with finite moments of all orders.
    Applying this bound in conjunction with Assumption~\ref{as:kernel}$(i)$, observe that
    \begin{equation}
        \begin{split}
            & \left| \frac{2}{n(n-1)} \sum_{i \ne j} \left\{ U_i(\hat{\gamma}, \hat{\theta})^2 U_j(\hat{\gamma}, \hat{\theta})^2 - U_i^2 U_j^2 \right\} \frac{1}{h} K_{ij}^2 (\beta^{(K)}_{\ell}; h) \right| \\
            \lesssim \ &\frac{\| \Delta_{\lambda} \|}{n(n-1)} \sum_{i \ne j} M_{ij, 1} \frac{1}{h} K_{ij} (\beta^{(K)}_{\ell}; h) + \frac{\| \Delta_{\lambda} \|^2}{n(n-1)} \sum_{i \ne j} M_{ij, 2} \frac{1}{h} K_{ij}(\beta^{(K)}_{\ell}; h). \label{proof:prop:null:diff_U}
        \end{split}
    \end{equation}
    By Assumption~\ref{as:kernel}$(ii)$, the first term on the right side can be bounded as
    \begin{equation}
        \begin{split}
        &\frac{\| \Delta_{\lambda} \|}{n(n-1)} \sum_{i \ne j} M_{ij, 1} \frac{1}{h} K_{ij} (\beta^{(K)}_{\ell}; h) \\
        \lesssim \ &\frac{\| \beta^{(K)}_{\ell} - \beta^{(0)}_{\ell} \| \| \Delta_{\lambda} \|}{h^2 n (n-1)} \sum_{i \ne j} M_{ij, 1} \| X_i - X_j \|
        +  \frac{\| \Delta_{\lambda} \|}{h n(n-1)}  \sum_{i \ne j} M_{ij,1} K_{ij} (\beta^{(0)}_{\ell}; h).
        \end{split}
    \end{equation}
   By Lemma~\ref{lem:rate_beta} and Assumptions~\ref{as:kernel}$(iii)$ and \ref{as:first}, $\| \beta^{(K)}_{\ell} - \beta^{(0)}_{\ell} \| \| \Delta_{\lambda} \| / h^2 = o_p((hn)^{-1/2})$, which is $o_p(1)$ by Assumption~\ref{as:kernel}$(iii)$.
   Hence, by Markov's inequality and Assumption~\ref{as:moment}$(i)$, the first term on the right side converges to zero in probability.
   For the second term, H\"older's inequality implies that $\mathbb{E}[M_{ij, 1} K_{ij}(\beta^{(0)}_{\ell}; h)] \lesssim \sqrt{\mathbb{E}[K_{ij}^2(\beta^{(0)}_{\ell}; h)]}$.
   Using the change of variable and Assumptions~\ref{as:kernel}$(i)$ and \ref{as:single_direction}$(ii)$, the latter term can be evaluated as $O(\sqrt{h})$.
   It now follows from Markov's inequality and Assumption~\ref{as:first} that
   \begin{equation}
    \frac{\| \Delta_{\lambda} \|}{h n(n-1)}  \sum_{i \ne j} M_{ij,1} K_{ij} (\beta^{(0)}_{\ell}; h) = O_p(\| \Delta_{\lambda} \| h^{-1/2}) = O_p((nh)^{-1/2}).
   \end{equation}
   The last term is $o_p(1)$ by Assumption~\ref{as:kernel}$(iii)$. Therefore, the first term on the right side of \eqref{proof:prop:null:diff_U} converges to zero in probability.
   For the second term on the right side of \eqref{proof:prop:null:diff_U}, Assumptions~\ref{as:kernel}$(i)$ and \ref{as:first}, together with Markov's inequality, show that this term equals $O_p((nh)^{-1})$, which is $o_p(1)$ by Assumption~\ref{as:kernel}$(iii)$.
   Consequently, the first term on the right side of \eqref{proof:prop:null:Sigma} converges to zero in probability.
   For the second term on the right side of \eqref{proof:prop:null:Sigma}, define $\Delta K_{ij} = K_{ij} (\beta^{(K)}_{\ell}; h) - K_{ij} (\beta^{(0)}_{\ell}; h)$.
   It then follows that
   \begin{equation}
    K_{ij}^2 (\beta_{\ell}^{(K)}; h) - K_{ij}^2(\beta^{(0)}_{\ell}; h) = 2 K_{ij} (\beta^{(0)}_{\ell}; h) \Delta K_{ij} + (\Delta K_{ij})^2.
   \end{equation}
   Applying this decomposition, the Cauchy-Schwarz inequality gives that
   \begin{equation}
    \begin{split}
    &\left| \frac{1}{h n(n-1)} \sum_{i \ne j} U_i^2 U_j^2 \left\{ K^2_{ij}(\beta^{(K)}_{\ell}; h) - K_{ij}^2 (\beta^{(0)}_{\ell}; h) \right\} \right| \\
    \lesssim \ &\left| \frac{1}{h n(n-1)} \sum_{i \ne j} U_i^2 U_j^2 K_{ij}(\beta_{\ell}^{(0)}; h) \Delta K_{ij} \right| 
    + \left|  \frac{1}{h n(n-1)} \sum_{i \ne j} U_i^2 U_j^2 (\Delta K_{ij})^2  \right| \\
    \lesssim \ &\sqrt{A_n C_n} + A_n,
    \end{split}
   \end{equation}
   where 
   \begin{equation}
    A_n := \frac{1}{h n(n-1)} \sum_{i \ne j} U_i^2 U_j^2 (\Delta K_{ij})^2,
    C_n := \frac{1}{h n(n-1)} \sum_{i \ne j} U_i^2 U_j^2 K_{ij}^2 (\beta_{\ell}^{(0)}; h).
   \end{equation}
   For $A_n$, by Assumption~\ref{as:kernel}$(ii)$, we have the bound
   \begin{equation}
    A_n \lesssim \frac{\| \beta^{(K)}_{\ell} - \beta^{(0)}_{\ell} \|^2}{h^3 n(n-1)} \sum_{i \ne j} U_i^2 U_j^2 \| X_i - X_j \|^2.
   \end{equation}
   By Lemma~\ref{lem:rate_beta} and Assumption~\ref{as:kernel}$(iii)$, $\|  \beta^{(K)}_{\ell} - \beta^{(0)}_{\ell} \|^2 / h^3 = o_p(1)$.
   Since the remaining term on the right side is $O_p(1)$ by Markov's inequality in conjunction with Assumptions~\ref{as:moment}$(i)$ and $(iii)$ and H\"older's inequality, we obtain $A_n=o_p(1)$.
   Meanwhile, by the argument leading to \eqref{proof:prop:null:convergence_expectation}, observe that $\mathbb{E}[U_i^2 U_j^2 K_{ij}^2 (\beta^{(0)}_{\ell}; h)] = O(h)$, by which we have $C_n = O_p(1)$.
   Consequently, the second term on the right side of \eqref{proof:prop:null:Sigma} converges to zero in probability.
   Finally, the last term on the right side of \eqref{proof:prop:null:Sigma} equals the following:
   \begin{equation}\label{proof:prop:null:nondegenerate}
    \frac{2}{n(n-1)} \sum_{i \ne j} \left\{ U_i^2 U_j^2 \frac{1}{h} K_{ij}^2 (\beta^{(0)}_{\ell}; h) 
    - \mathbb{E} \left[ U_i^2 U_j^2 \frac{1}{h} K_{ij}^2 (\beta^{(0)}_{\ell}; h) \right] \right\} 
    + 2 \mathbb{E} \left[ U_i^2 U_j^2 \frac{1}{h} K_{ij}^2 (\beta^{(0)}_{\ell}; h) \right].
   \end{equation}
   For the $U$-statistic term, as in the proof for the convergence of \eqref{proof:prop:null:H4}, we can show that
   \begin{equation}
    \mathbb{E} \left[ \left\{ U_i^2 U_j^2 \frac{1}{h} K_{ij}^2 (\beta^{(0)}_{\ell}; h) \right\}^2 \right] = h^2 O(h^{-3}) = O(h^{-1}) = o(n),
   \end{equation}
   where the last equality follows from Assumption~\ref{as:kernel}$(iii)$.
   Hence, by Lemma 3.1 of \cite{zheng1996joe}, the $U$-statistic term in \eqref{proof:prop:null:nondegenerate} converges to zero in probability.
   Moreover, similarly to \eqref{proof:prop:null:convergence_expectation}, we can show that
   \begin{equation}
    2 \mathbb{E} \left[ U_i^2 U_j^2 \frac{1}{h} K_{ij}^2 (\beta^{(0)}_{\ell}; h) \right] \to
    2\mathbb{E} \left[ f_{X^{\top}\beta^{(0)}_{\ell}} (X^{\top}\beta^{(0)}_{\ell}) \sigma^4_{\ell} (X^{\top} \beta^{(0)}_{\ell}) \right] \int^{\infty}_{-\infty} K^2(z) dz.
   \end{equation}
   Consequently, it follows that
   \begin{equation}
    \hat{\Sigma}_n (\beta^{(K)}_{\ell}) \to_p  2\mathbb{E} \left[ f_{X^{\top} \beta^{(0)}_{\ell}} (X^{\top} \beta^{(0)}_{\ell}) \sigma^4_{\ell} (X^{\top} \beta^{(0)}_{\ell}) \right] \int^{\infty}_{-\infty} K^2(z) dz.
   \end{equation}

   Now, observe that 
   \begin{equation}
     (I_n(\beta^{(K)}_{1}), \dots, I_n(\beta^{(K)}_L))^{\top} = \hat{\Lambda} (n h^{1/2} V_n(\beta^{(K)}_1), \dots, n h^{1/2} V_n(\beta^{(K)}_{L}))^{\top},
   \end{equation}
   where $\hat{\Lambda}$ is a diagonal matrix whose $\ell$-th diagonal element equals $1/\sqrt{\hat{\Sigma}_n (\beta^{(K)}_{\ell})}$.
   Using Slutsky's theorem in conjunction with the convergence results above, $(I_n(\beta^{(K)}_1), \dots, I_n(\beta^{(K)}_L))^{\top}$ converges in distribution to the multivariate standard normal distribution.
   Hence, $T_n$ converges in distribution to the maximum of the absolute values of the coordinates of a standard multivariate normal random vector.
\end{proof}

\begin{proof}[Proof of Proposition~\ref{prop:bootstrap}]
    Let $\{\xi_i\}_{i=1}^n$ be a sequence of bootstrap multipliers
    satisfying Assumption~\ref{as:bootstrap_weights}.
    The enlarged observations $(W_i,\xi_i)$ are then i.i.d.,
    and all unconditional probabilities in this proof refer to
    the joint law of the data and multipliers.
    Let $\mathbb{E}^*$ denote the expectation conditional on the original sample $\{ W_i \}_{i = 1}^n$.
    Let $\hat{\theta}^*$ denote the least-squares estimate obtained
    from the bootstrap outcomes
    $Y_i^*=\mu(X_i;\hat{\theta})+\xi_i\hat{U}_i$.
    Write $\hat{U}_i^* := Y_i^*-\mu(X_i;\hat{\theta}^*)$
    for the corresponding bootstrap residual.
    For $\ell=1,\dots,L$, let $\beta_\ell^*$ denote the direction
    obtained by starting at $\beta_\ell^{(0)}$ and taking $K$
    gradient descent steps using these bootstrap residuals.
    Let $I_n^*(\beta_\ell^*)$ denote the resulting direction-specific
    bootstrap statistic and define
    \[
        \mathbf{I}_n^*
       := (I_n^*(\beta_1^*),\dots,I_n^*(\beta_L^*))^\top,
        \qquad
        T_n^* = \max_{1 \le \ell \le L} |I_n^*(\beta^*_{\ell})|.
    \]

    We first show that, under the null hypothesis, the unconditional distribution of $\mathbf{I}_n^*$ converges to $N_L(0,I_L)$, the limiting distribution of the original vector of direction-specific statistics.
    For each enlarged observation $(W_i,\xi_i)$, define the pseudo-outcome and residual by
    \begin{equation}
        \mathcal{Y}_i(\gamma, \vartheta) = \mu(X_i; \vartheta) + \xi_i U_i(\gamma, \vartheta),
        \quad
        \mathcal{U}_i(\gamma, \vartheta, \theta) = \mathcal{Y}_i (\gamma, \vartheta) - \mu(X_i; \theta).
    \end{equation}
    In the bootstrap setting, $(\hat{\gamma},\hat{\theta})$ estimates the first-stage parameter $(\gamma,\vartheta)$ used to construct the pseudo-outcome, while $\hat{\theta}^*$ estimates the regression parameter $\theta$.
    Since $\mathcal{Y}_i(\hat{\gamma},\hat{\theta})=Y_i^*$, the bootstrap residual and its oracle counterpart can be written as
    \begin{equation}
        \hat{U}^*_i = \mathcal{U}_i(\hat{\gamma}, \hat{\theta}, \hat{\theta}^*), \quad
        \mathcal{U}_i (\gamma_0, \theta_0, \theta_0) = \xi_i U_i.
    \end{equation}
    By Assumption~\ref{as:bootstrap_weights}, $\mathbb{E}[\mathcal{U}_i(\gamma_0,\theta_0,\theta_0)\mid X_i]=0$.
    Thus the null hypothesis is satisfied in this setting.
    To apply the argument in the proof of Proposition~\ref{prop:null} here, it remains to verify Assumptions~\ref{as:moment}--\ref{as:gdupdate} with $U_i(\gamma, \theta)$ replaced by $\mathcal{U}_i(\gamma, \vartheta, \theta)$, and $(\hat{\gamma}, \hat{\theta})$ replaced by $(\hat{\gamma}, \hat{\theta}, \hat{\theta}^*)$.
    Notice that
    \begin{equation}
        \mathcal{U}_i(\gamma, \vartheta, \theta) = U_i(\gamma, \theta) + (\xi_i - 1) U_i (\gamma, \vartheta).
    \end{equation}
    By this representation in conjunction with Assumption~\ref{as:bootstrap_weights}, we can verify Assumptions~\ref{as:moment}$(ii)$, $(iii)$ and $(iv)$, \ref{as:single_direction}$(iii)$, $(iv)$ and $(v)$, and \ref{as:cross_direction}$(ii)$.
    The required estimation rates follow immediately from Assumptions~\ref{as:first} and \ref{as:bootstrap_estimation}.
    Consequently, the desired unconditional weak convergence of $\mathbf{I}_n^*$ follows by the argument in the proof of Proposition~\ref{prop:null}.
    In particular, let
    \begin{equation}
        \begin{split}
        V^0_{n, \xi} (\beta^{(0)}_{\ell}) &= \frac{1}{n (n-1)} \sum_{i \ne j} \xi_i \xi_j U_i U_j h^{-1} K_{ij} (\beta^{(0)}_{\ell}; h), \\
        \omega_{\ell}^2 &= 2\mathbb{E} \left[ f_{X^{\top} \beta^{(0)}_{\ell}} (X^{\top} \beta^{(0)}_{\ell}) \sigma^4_{\ell} (X^{\top} \beta^{(0)}_{\ell}) \right] \int^{\infty}_{-\infty} K^2(z) dz,
        \end{split}
    \end{equation}
    for $\ell = 1, \dots, L$ and $Q_n = (nh^{1/2}V^0_{n, \xi} (\beta^{(0)}_{\ell})/\omega_{\ell})_{\ell=1}^L$. It then follows that
    \begin{equation}
        \mathbf{I}^*_n = Q_n + o_p(1).
    \end{equation}

    Let $C^2_b (\mathbb{R}^L)$ be the space of all bounded, twice continuously differentiable functions $g: \mathbb{R}^L \to \mathbb{R}$ with bounded first and second derivatives.
    We next show that, for any $g \in C^2_b (\mathbb{R}^L)$,
    \begin{equation}
        \Var( \mathbb{E}^*[g(Q_n)]) \to 0.
    \end{equation}
    By symmetry of the kernel, $Q_n$ can be expressed as
    \begin{equation}
        Q_n = \sum_{i = 1}^n \sum_{j > i}^n \xi_i \xi_j A_{ij}, \quad 
        A_{ij} = \frac{2 U_i U_j}{(n-1) \sqrt{h}} \left( \frac{K_{ij}(\beta^{(0)}_{\ell}; h)}{\omega_{\ell}} \right)_{\ell = 1}^{L},
    \end{equation}
    and $A_{ij} = A_{ji}$.
    Let $Q_{n, -i}$ denote the sum obtained from $Q_n$ by deleting all terms involving observation $i$, keeping the normalization and bandwidth unchanged.
    Set
    \begin{equation}
        \Delta_{i} = Q_{n} - Q_{n, -i} = \xi_{i} \sum_{j = 1, j \ne i}^n \xi_{j} A_{ij}.
    \end{equation}
    By Taylor's theorem,
    \begin{equation}
        g(Q_n) - g(Q_{n, -i}) = \nabla g(Q_{n, -i})^{\top} \Delta_i + \frac{1}{2} \Delta_i^{\top} \nabla^2 g(\bar{Q}) \Delta_i, \label{prop:bootstrap_taylor}
    \end{equation}
    where $\bar{Q}$ lies on the segment between $Q_{n}$ and $Q_{n, -i}$. Observe that
    \begin{equation}
        \mathbb{E}^* [\nabla g(Q_{n, -i})^{\top} \Delta_i] 
        = \mathbb{E}^* \left[ \nabla g(Q_{n, -i})^{\top} \mathbb{E} [ \Delta_i \mid \{ W_{i} \}_{i = 1}^n, \{ \xi_{j} \}_{j = 1, j \ne i}^n] \right] = 0,
    \end{equation}
    where the last equality follows from Assumption~\ref{as:bootstrap_weights}.
    Moreover, by the choice of $g$, there exists a finite constant $C_{g} > 0$ such that
    \begin{equation}
        \left| \frac{1}{2} \Delta_i^{\top} \nabla^2 g(\bar{Q}) \Delta_i \right| \le C_{g} \| \Delta_i \|^2.
    \end{equation}
    In view of \eqref{prop:bootstrap_taylor}, 
    \begin{equation}
        | \mathbb{E}^* [g (Q_n)] - \mathbb{E}^* [g(Q_{n, -i})] | \le C_{g} \mathbb{E}^{*}[\| \Delta_i \|^2] = C_g \sum_{j = 1, j \ne i}^n \| A_{ij} \|^2,
    \end{equation}
    where the last equality is from Assumption~\ref{as:bootstrap_weights}.
    Because $\mathbb{E}^{*}[g(Q_{n, -i})]$ is a measurable function of $(W_j)_{j \ne i}$,
    it follows from Theorem 3.1 of \cite{blm2013} (Efron-Stein inequality) that 
    \begin{equation}
        \begin{split}
        \Var(\mathbb{E}^* [g(Q_{n})]) &\le \sum_{i = 1}^n \mathbb{E} [ \{\mathbb{E}^*[g(Q_n)] - \mathbb{E}^*[g(Q_{n, -i})] \}^2 ] \\
        &\lesssim \sum_{i = 1}^n \mathbb{E} \left[ \left( \sum_{j = 1, j \ne i}^n \| A_{ij} \|^2 \right)^2  \right] \le n (n-1)^2 \mathbb{E} [\| A_{12} \|^4],
        \end{split}
    \end{equation}
    where the last inequality follows from the Cauchy-Schwarz inequality.
    Applying the Cauchy–Schwarz inequality again and recalling that $L$ is fixed, we obtain
    \begin{equation}
        \mathbb{E}[\| A_{12} \|^4] \lesssim \frac{1}{n^4 h^2} \sum_{\ell = 1}^L \mathbb{E}[U_1^4 U_2^4 K_{12}(\beta^{(0)}_{\ell}; h)^4].
    \end{equation}
    Taking $\ell_1 = \ell_2 = \ell_3 = \ell_4 = \ell$ in \eqref{prop:null:proof:fourth_moment} and using the bound derived immediately thereafter, we obtain
    \begin{equation}
        \mathbb{E}[U_1^4 U_2^4 K_{12}(\beta^{(0)}_{\ell}; h)^4] = O(h).
    \end{equation}
    Consequently, $\Var(\mathbb{E}^*[g(Q_n)]) = O((nh)^{-1}) \to 0$ by Assumption~\ref{as:kernel}$(iii)$.

    Let $\mathcal{Z} = (\mathcal{Z}_1, \dots, \mathcal{Z}_{L})$ be an $L$-variate standard normal random vector.
    We next show that, for any $g \in C^2_b (\mathbb{R}^L)$, 
    \begin{equation}\label{prop:bootstrap:prob_convergence}
        \mathbb{E}^* [g(\mathbf{I}^*_n)] \to_p \mathbb{E} [g(\mathcal{Z})].
    \end{equation}
    Fix $g \in C^2_b (\mathbb{R}^L)$.
    Since $Q_n \to_d \mathcal{Z}$ and $g$ is bounded and continuous, $\mathbb{E}[g(Q_n)] \to \mathbb{E}[g(\mathcal{Z})]$.
    It then follows that
    \begin{equation}\label{prop:bootstrap:L2_bound}
        \mathbb{E} [ \{ \mathbb{E}^*[g(Q_n)] - \mathbb{E}[g(\mathcal{Z})] \}^2 ] 
        = \Var (\mathbb{E}^*[g(Q_n)]) + ( \mathbb{E}[g(Q_n)] - \mathbb{E}[g(\mathcal{Z})] )^2 \to 0.
    \end{equation}
    Moreover, because $g$ is bounded and Lipschitz continuous,
    \begin{equation}
        \mathbb{E}[ | \mathbb{E}^*[g(\mathbf{I}^*_n)]  - \mathbb{E}^*[g(Q_n)] | ] 
        \le \mathbb{E}[| g(\mathbf{I}^*_n) - g(Q_n)|] \lesssim \mathbb{E}[ 1 \land \| \mathbf{I}^*_n - Q_n \| ].
    \end{equation}
    As $\mathbf{I}^*_n - Q_n$ converges in distribution to zero, the right side goes to zero.
    Combining this with \eqref{prop:bootstrap:L2_bound}, we obtain \eqref{prop:bootstrap:prob_convergence}.

    We then show the following pointwise convergence.
    \begin{equation}\label{proof:bootstrap:cdf_convergence}
        \mathbb{P}^* (T_n^* \le t) \to_p \mathbb{P} \left( \max_{1 \le \ell \le L} |\mathcal{Z}_{\ell}| \le t  \right) \quad \text{for all} \ t \in \mathbb{R}.
    \end{equation}
    Notice that, when $t > 0$, $\mathbbm{1}(T_n^{*} \le t) = \mathbbm{1} (\mathbf{I}^*_n \in [-t, t]^{L})$.
    We approximate the latter indicator function by smooth functions.
    Choose a nonincreasing function $\rho \in C^2_b (\mathbb{R})$ taking values in $[0, 1]$ such that $\rho(x) = 1$ for $x \le 0$ and $\rho(x) = 0$ for $x \ge 1$.
    For $s \ge 0$ and $\delta > 0$, set
    \begin{equation}
        g_{s, \delta} (x) = \prod_{\ell = 1}^L \rho \left( \frac{x_{\ell} - s}{\delta} \right) \rho \left( \frac{-x_{\ell} - s}{\delta} \right) \quad
        \text{for} \ x = (x_1, \dots, x_L).
    \end{equation}
    Each $g_{s, \delta}$ belongs to $C^2_{b} (\mathbb{R}^L)$. Fix $0 < \delta < t$. Then, for all $x \in \mathbb{R}^L$,
    \begin{equation}\label{proof:bootstrap:five}
        \mathbbm{1} (x \in [-(t - \delta), t-\delta]^{L}) \le g_{t - \delta, \delta} (x) 
        \le \mathbbm{1} (x \in [-t, t]^{L}) \le g_{t, \delta}(x) 
        \le \mathbbm{1} (x \in [-(t + \delta), t+\delta]^{L}).
    \end{equation}
    Consequently, we have
    \begin{equation}
        \mathbb{E}^* [g_{t-\delta, \delta} (\mathbf{I}^*_n )] 
        \le \mathbb{P}^* (T_n^* \le t) \le \mathbb{E}^* [g_{t, \delta}(\mathbf{I}^*_n )].
    \end{equation}
    By \eqref{prop:bootstrap:prob_convergence},
    \begin{equation}
        \mathbb{E}[g_{t-\delta, \delta} (\mathcal{Z})] + o_p(1) \le \mathbb{P}^* (T_n^* \le t) \le \mathbb{E} [g_{t, \delta}(\mathcal{Z})] + o_p(1).
    \end{equation}
    Applying the far left and right inequalities of \eqref{proof:bootstrap:five}, we obtain
    \begin{equation}\label{proof:bootstrap:inequality:remainder}
        \mathbb{P} \left( \max_{1 \le \ell \le L} |\mathcal{Z}_{\ell}|  \le t - \delta \right) - R_{n, \delta} \le \mathbb{P}^* (T_n^* \le t) 
        \le \mathbb{P} \left( \max_{1 \le \ell \le L} |\mathcal{Z}_{\ell}|  \le t + \delta \right) + R_{n, \delta},
    \end{equation}
    where $R_{n, \delta}$ is a nonnegative random variable converging to zero in probability.
    For any $\varepsilon > 0$, the continuity of the c.d.f. of $\max_{1 \le \ell \le L} |\mathcal{Z}_{\ell}|$ implies that there exists a sufficiently small $\delta > 0$ such that
    \begin{equation}
        \mathbb{P} \left( \max_{1 \le \ell \le L} |\mathcal{Z}_{\ell}|  \le t + \delta \right)
        - \mathbb{P} \left( \max_{1 \le \ell \le L} |\mathcal{Z}_{\ell}|  \le t - \delta \right) < \varepsilon.
    \end{equation}
    Then, in view of \eqref{proof:bootstrap:inequality:remainder}, 
    \begin{equation}
        \begin{split}
        \left|\mathbb{P}^* (T_n^* \le t) - \mathbb{P} \left( \max_{1 \le \ell \le L} |\mathcal{Z}_{\ell}|  \le t \right)\right| &\le \mathbb{P} \left( \max_{1 \le \ell \le L} |\mathcal{Z}_{\ell}|  \le t + \delta \right)
        - \mathbb{P} \left( \max_{1 \le \ell \le L} |\mathcal{Z}_{\ell}|  \le t - \delta \right) + R_{n, \delta} \\
        &\le \varepsilon + R_{n, \delta}.
        \end{split}
    \end{equation}
    Because $R_{n, \delta} \to_p 0$ and $\varepsilon > 0$ is arbitrary, \eqref{proof:bootstrap:cdf_convergence} holds for any $t > 0$.
    For $t = 0$, take $\varepsilon > 0$ arbitrarily. We can take $\delta > 0$ such that $\mathbb{P} \left( \max_{1 \le \ell \le L} |\mathcal{Z}_{\ell}| \le \delta \right) < \varepsilon$.
    By monotonicity of the c.d.f., 
    \begin{equation}
        0 \le \mathbb{P}^*(T_n^* \le 0) \le \mathbb{P}^*(T_n^* \le \delta) 
        < \left| \mathbb{P}^*(T_n^* \le \delta) -  \mathbb{P} \left( \max_{1 \le \ell \le L} |\mathcal{Z}_{\ell}|  \le \delta  \right) \right| + \varepsilon.
    \end{equation}
    Because the right side converges to $\varepsilon$ in probability, \eqref{proof:bootstrap:cdf_convergence} holds for $t = 0$ as well.
    For $t < 0$, \eqref{proof:bootstrap:cdf_convergence} is trivial because both $\mathbb{P}^* (T_n^* \le t)$ and the limit are zero.

    The uniform version of \eqref{proof:bootstrap:cdf_convergence} follows by the same argument as in the proof of Lemma~2.11 of \cite{vaart1998}.
    By Proposition~\ref{prop:null} and Lemma~2.11 of \cite{vaart1998}, the c.d.f. of $T_n$ also converges uniformly to the same limit.
    Hence, the desired conclusion follows by the triangle inequality.
\end{proof}

\section{Supporting lemmas}\label{app:supporting_lemmas}
\begin{lemma}\label{lem:rate_beta}
    Suppose that the assumptions of Proposition~\ref{prop:null} hold. Then, under the null hypothesis, $\max_{1 \le \ell \le L} \| \beta_{\ell}^{(K)} - \beta_{\ell}^{(0)} \| = O_p(n^{-1})$.
\end{lemma}
\begin{proof}
    For fixed $\beta$, the least-squares estimator from linearly regressing $U_i(\hat{\gamma}, \hat{\theta})$ on $q(X_i^{\top}\beta)$ is given as
    \begin{equation}
        \hat{\alpha}(\beta) := \left( \frac{1}{n} \sum_{i = 1}^n q(X^{\top}_i\beta) q(X_i^{\top}\beta)^{\top} \right)^{-1} \frac{1}{n} \sum_{i = 1}^n q(X_i^{\top}\beta) U_i(\hat{\gamma}, \hat{\theta}).
    \end{equation}
    Let $B_{\ell} := \{ \beta : \| \beta - \beta^{(0)}_{\ell} \| \le \delta \}$ be a $\delta$-neighborhood of $\beta^{(0)}_{\ell}$ for $\delta$ specified in Assumption~\ref{as:gdupdate}$(ii)$.
    We first show that $\sup_{\beta \in B_{\ell}} \| \hat{\alpha}(\beta) \| = O_p(n^{-1/2})$.
    Letting $U_i := U_i (\gamma_0, \theta_0)$ and $\hat{U}_i := U_i(\hat{\gamma}, \hat{\theta})$, observe that
    \begin{equation}\label{eq:alpha_sup_bound}
        \begin{split}
        \sup_{\beta \in B_{\ell}} \| \hat{\alpha}(\beta) \| \le \ &\sup_{\beta \in B_{\ell}} \left\| \left( \frac{1}{n} \sum_{i = 1}^n q(X_i^{\top}\beta) q(X_i^{\top}\beta)^{\top} \right)^{-1} \right\|_{\mathrm{op}}
        \sup_{\beta \in B_{\ell}} \left\| \frac{1}{n} \sum_{i = 1}^n q(X_i^{\top}\beta) U_i \right\| \\
            &+ \sup_{\beta \in B_{\ell}} \left\| \left( \frac{1}{n} \sum_{i = 1}^n q(X_i^{\top}\beta) q(X_i^{\top}\beta)^{\top} \right)^{-1} \right\|_{\mathrm{op}} 
            \sup_{\beta \in B_{\ell}} \left\|  \frac{1}{n} \sum_{i = 1}^n q(X_i^{\top}\beta) (\hat{U}_i - U_i) \right\|,
        \end{split}
    \end{equation}
    where $\| \cdot \|_{\mathrm{op}}$ is the operator norm of a matrix.

    For the right side of \eqref{eq:alpha_sup_bound}, we prove that 
    \begin{equation}
        \sup_{\beta \in B_{\ell}} \left\| \left( \frac{1}{n} \sum_{i = 1}^n q(X_i^{\top}\beta) q(X_i^{\top}\beta)^{\top} \right)^{-1} \right\|_{\mathrm{op}} = O_p(1). \label{eq:op_bigO}
    \end{equation}
    Observe that
    \begin{equation}
        \sup_{\beta \in B_{\ell}} \left\| \frac{1}{n} \sum_{i = 1}^n q(X_i^{\top}\beta) q(X_i^{\top}\beta)^{\top} - \mathbb{E}[q(X_i^{\top}\beta) q(X_i^{\top}\beta)^{\top}]  \right\|_{\mathrm{op}} \to_p 0, \label{eq:op_convergence}
    \end{equation}
    by Lemma 2.4 of \cite{NeweyMcFadden1994handbook} in conjunction with Assumption~\ref{as:gdupdate}$(i)$, the compactness of $B_{\ell}$, and the equivalence of any norms in a finite-dimensional vector space.
    For a symmetric matrix $A$, let $\lambda_{\min}(A)$ be the minimum eigenvalue of $A$. Then, we have 
    \begin{equation}
        \begin{split}
        &\left| \lambda_{\min} \left( \frac{1}{n} \sum_{i = 1}^n q(X_i^{\top}\beta)  q(X_i^{\top}\beta)^{\top}  \right) - \lambda_{\min} \left(\mathbb{E}\left[q(X_i^{\top}\beta) q(X_i^{\top}\beta)^{\top}\right]\right)\right| \\
        \le \ & \left\|  \frac{1}{n} \sum_{i = 1}^n q(X_i^{\top}\beta)  q(X_i^{\top}\beta)^{\top} -  \mathbb{E}\left[q(X_i^{\top}\beta) q(X_i^{\top}\beta)^{\top}\right] \right\|_{\mathrm{op}}
        \end{split}
    \end{equation}
    It follows that
    \begin{equation}
        \begin{split}
        &\inf_{\beta \in B_{\ell}} \left\{ \lambda_{\min} \left( \frac{1}{n} \sum_{i = 1}^n q(X_i^{\top}\beta)  q(X_i^{\top}\beta)^{\top} \right) \right\} \\
        \ge \ &\inf_{\beta \in B_{\ell}} \left\{ \lambda_{\min} \left(\mathbb{E}\left[q(X_i^{\top}\beta) q(X_i^{\top}\beta)^{\top}\right]\right) \right\}
        - \sup_{\beta \in B_{\ell}} \left\|  \frac{1}{n} \sum_{i = 1}^n q(X_i^{\top}\beta)  q(X_i^{\top}\beta)^{\top} -  \mathbb{E}\left[q(X_i^{\top}\beta) q(X_i^{\top}\beta)^{\top}\right] \right\|_{\mathrm{op}}.
        \end{split}
    \end{equation}
    By \eqref{eq:op_convergence} and Assumption~\ref{as:gdupdate}$(ii)$, the left side is larger than some positive constant with probability approaching one.
    Hence, the bound \eqref{eq:op_bigO} holds.

    Subsequently, on the right side of \eqref{eq:alpha_sup_bound}, we show that
    \begin{equation}\label{eq:q_U_convergence}
        \sup_{\beta \in B_{\ell}} \left\| \frac{1}{n} \sum_{i = 1}^n q(X_i^{\top}\beta) U_i \right\| = O_p(n^{-1/2}).
    \end{equation}
    Without loss of generality, we may assume that $q(X_i^{\top}\beta)$ is one-dimensional.
    Consider a class of functions $\mathcal{F} := \{ q(X_i^{\top}\beta) U_i : \beta \in B_{\ell} \}$.
    By Assumption~\ref{as:gdupdate}$(i)$, for any $\beta, \tilde{\beta} \in B_{\ell}$,
    \begin{equation}
        |q(X_i^{\top}\beta)U_i - q(X_i^{\top}\tilde{\beta})U_i| \le C_0 |U_i| \| X_i \| \| \beta - \tilde{\beta} \|.
    \end{equation}
    Note that $C_0 |U_i| \| X_i \|$ is square-integrable by Assumption~\ref{as:moment}$(i)$ and $(iii)$. 
    Hence, by Theorem~19.5 and Example~19.7 of \cite{vaart1998}, $\mathcal{F}$ is a Donsker class. Since $\mathbb{E}[q(X_i^{\top}\beta) U_i] = 0$ under the null hypothesis, \eqref{eq:q_U_convergence} follows.

    On the right side of \eqref{eq:alpha_sup_bound}, we lastly show that
    \begin{equation}\label{eq:q_U_diff_convergence}
        \sup_{\beta \in B_{\ell}} \left\|  \frac{1}{n} \sum_{i = 1}^n q(X_i^{\top}\beta) (\hat{U}_i - U_i) \right\| = O_p(n^{-1/2}).
    \end{equation}
    Using the decomposition~\eqref{proof:prop:null:taylor}, this follows from Assumptions~\ref{as:moment}$(iii)$ and $(iv)$, \ref{as:first}, and \ref{as:gdupdate}$(i)$.
    Consequently, from \eqref{eq:alpha_sup_bound}, we obtain
    \begin{equation}
        \sup_{\beta \in B_{\ell}} \| \hat{\alpha} (\beta) \| = O_p(n^{-1/2}).
    \end{equation}

    Now, for the update in \eqref{eq:gdupdate}, we observe that
    \begin{equation}\label{eq:bound_update}
        \begin{split}
        &\sup_{\beta \in B_{\ell}} \left\| \frac{1}{n} \sum_{i=1}^n \{ \hat{U}_i - \hat{\alpha}(\beta)^{\top} q(X_i^{\top}\beta) \} \hat{\alpha}(\beta)^{\top} q'(X_i^{\top}\beta) X_i \right\| \\
        \le \ & \sup_{\beta \in B_{\ell}} \left\| \frac{1}{n} \sum_{i = 1}^n \hat{U}_i X_i q'(X_i^{\top}\beta)^{\top} \hat{\alpha}(\beta) \right\|
        + \sup_{\beta \in B_{\ell}} \left\| \frac{1}{n} \sum_{i = 1}^n \hat{\alpha}(\beta)^{\top} q(X_i^{\top}\beta) X_i q'(X_i^{\top}\beta)^{\top} \hat{\alpha}(\beta) \right\|.
        \end{split}
    \end{equation}
    We bound the two suprema on the right side in turn.

    For the first term, observe that
    \begin{equation} \label{eq:sup_q_derivative_bound}
        \sup_{\beta \in B_{\ell}} \left\| \frac{1}{n} \sum_{i = 1}^n \hat{U}_i X_i q'(X_i^{\top}\beta)^{\top} \hat{\alpha}(\beta) \right\|
        \le \sup_{\beta \in B_{\ell}} \left\| \frac{1}{n} \sum_{i = 1}^n \hat{U}_i X_i q'(X_i^{\top}\beta)^{\top}\right\|_{\mathrm{op}} \sup_{\beta \in B_{\ell}} \| \hat{\alpha} (\beta) \|.
    \end{equation}
    For the first factor on the right side, the triangle inequality yields that
    \begin{equation}
        \sup_{\beta \in B_{\ell}} \left\| \frac{1}{n} \sum_{i = 1}^n \hat{U}_i X_i q'(X_i^{\top}\beta)^{\top}\right\|_{\mathrm{op}} 
        \le
        \sup_{\beta \in B_{\ell}} \left\| \frac{1}{n} \sum_{i = 1}^n U_i X_i q'(X_i^{\top}\beta)^{\top} \right\|_{\mathrm{op}}
        + \sup_{\beta \in B_{\ell}} \left\| \frac{1}{n} \sum_{i = 1}^n (\hat{U}_i - U_i) X_i q'(X_i^{\top}\beta)^{\top} \right\|_{\mathrm{op}}.
    \end{equation}
    Similarly to \eqref{eq:q_U_convergence}, we can show that the first term on the right side is $O_p(n^{-1/2})$ by Assumptions~\ref{as:moment}$(i)$ and $(iii)$, and \ref{as:gdupdate}$(i)$.
    Then, similarly to \eqref{eq:q_U_diff_convergence}, the second term is also $O_p(n^{-1/2})$ in light of Assumptions~\ref{as:moment}$(i)$, $(iii)$ and $(iv)$, \ref{as:first} and \ref{as:gdupdate}$(i)$.
    Together with $\sup_{\beta \in B_{\ell}} \| \hat{\alpha}(\beta) \| = O_p(n^{-1/2})$, 
    the term in \eqref{eq:sup_q_derivative_bound} is $O_p(n^{-1})$.

    For the second supremum on the right side of \eqref{eq:bound_update}, observe that
    \begin{equation}
         \sup_{\beta \in B_{\ell}} \left\| \frac{1}{n} \sum_{i = 1}^n \hat{\alpha}(\beta)^{\top} q(X_i^{\top}\beta) X_i q'(X_i^{\top}\beta)^{\top} \hat{\alpha}(\beta) \right\|
         \le \sup_{\beta \in B_{\ell}} \left\{  \| \hat{\alpha} (\beta) \|^2 \frac{1}{n} \sum_{i = 1}^n \| q(X_i^{\top}\beta) \| \| X_i q'(X_i^{\top}\beta)^{\top} \|_{\mathrm{op}} \right\}.
    \end{equation}
    By Assumptions~\ref{as:moment}$(i)$ and \ref{as:gdupdate}$(i)$ and the fact that $\sup_{\beta \in B_{\ell}} \| \hat{\alpha} (\beta) \| = O_p(n^{-1/2})$, the right side is $O_p(n^{-1})$.
    Consequently, the update term in \eqref{eq:bound_update} is $O_p(n^{-1})$.

    We are now in a position to prove the statement of the lemma.
    It is enough to show that $\| \beta^{(K)}_{\ell} - \beta_{\ell}^{(0)} \| = O_p(n^{-1})$ for any $\ell = 1, \dots, L$.
    We show this statement by mathematical induction on $K$.
    When $K = 1$, observe that, by Assumption~\ref{as:gdupdate}$(iii)$,
    \begin{equation}
        \| \beta^{(1)}_{\ell} - \beta^{(0)}_{\ell} \| \lesssim \left\|  \frac{1}{n} \sum_{i = 1}^n (U_i(\hat{\gamma}, \hat{\theta}) - \hat{\alpha}(\beta_{\ell}^{(0)})^{\top}q(X_i^{\top}\beta^{(0)}_{\ell})) \hat{\alpha}^{\top}(\beta^{(0)}_{\ell}) q'(X_i^{\top}\beta^{(0)}_{\ell}) X_i \right\|.
    \end{equation}
    $\beta^{(0)}_{\ell}$ clearly belongs to $B_{\ell}$, so $\| \beta_{\ell}^{(1)} - \beta_{\ell}^{(0)} \| = O_p(n^{-1})$ follows.
    Now assume that $\| \beta^{(K)}_{\ell} - \beta^{(0)}_{\ell} \| = O_p(n^{-1})$ for $K = k-1$ with $k \ge 2$.
    Then observe that
    \begin{equation}
        \| \beta_{\ell}^{(k)} - \beta_{\ell}^{(0)} \| \le  \| \beta_{\ell}^{(k-1)} - \beta_{\ell}^{(0)} \| + \| \beta_{\ell}^{(k)} - \beta_{\ell}^{(k-1)} \|.
    \end{equation}
    The first term on the right side is $O_p(n^{-1})$ by the induction hypothesis. The second term can be evaluated as
    \begin{equation}
        \| \beta_{\ell}^{(k)} - \beta_{\ell}^{(k-1)} \| \lesssim \left\|  \frac{1}{n} \sum_{i = 1}^n (U_i(\hat{\gamma}, \hat{\theta}) - \hat{\alpha}(\beta_{\ell}^{(k-1)})^{\top}q(X_i^{\top}\beta^{(k-1)}_{\ell})) \hat{\alpha}^{\top}(\beta^{(k-1)}_{\ell}) q'(X_i^{\top}\beta^{(k-1)}_{\ell}) X_i \right\|
    \end{equation}
    By the induction hypothesis, $\beta^{(k-1)}_{\ell}$ is contained in $B_{\ell}$ with probability approaching one.
    Hence, the right side is $O_p(n^{-1})$.
    As a result, $\| \beta_{\ell}^{(k)} - \beta_{\ell}^{(0)} \| = O_p(n^{-1})$ for every fixed integer $k$.
\end{proof}

\begin{lemma}\label{lem:first_order_mixed}
    Suppose that the assumptions of Proposition~\ref{prop:null} hold. Then, under the null hypothesis,
    \begin{equation}
            \sup_{\beta \in B_n} \left| \frac{n h^{1/2}}{n (n-1)} \sum_{i \ne j} U_i \dot{U}_j^{\top} (\hat{\lambda} - \lambda_0) h^{-1} K_{ij}(\beta; h) \right| \to_{p} 0.
    \end{equation}
\end{lemma}
\begin{proof}
    By the Cauchy-Schwarz inequality,
    \begin{equation}
        \begin{split}
        &\sup_{\beta \in B_n} \left| \frac{n h^{1/2}}{n (n-1)} \sum_{i \ne j} U_i \dot{U}_j^{\top} (\hat{\lambda} - \lambda_0) h^{-1} K_{ij}(\beta; h) \right| \\
        \leq \ &\sup_{\beta \in B_n} \left\| \frac{n h^{1/2}}{n^{3/2} (n-1)} \sum_{i \ne j} U_i \dot{U}_j^{\top} h^{-1} K_{ij}(\beta; h) \right\| \sqrt{n} \| \hat{\lambda} - \lambda_0\|
        \end{split}
    \end{equation}
    By Assumption~\ref{as:first}, it suffices to show that
    \begin{equation}
        \sup_{\beta \in B_n} \left\|\frac{n h^{1/2}}{n^{3/2} (n-1)} \sum_{i \ne j} U_i \dot{U}_j^{\top} h^{-1} K_{ij}(\beta; h) \right\| \to_p 0.
    \end{equation}
    Without loss of generality, we may assume that $\dot{U}_j$ is one-dimensional. 
    By Assumption~\ref{as:kernel}$(i)$, we can symmetrize the $U$-statistic as
    \begin{equation}
        \begin{split}
            &\frac{n h^{1/2}}{n^{3/2} (n-1)} \sum_{i \ne j} U_i \dot{U}_j h^{-1} K_{ij}(\beta; h) \\
            = \ &\frac{\sqrt{n}}{n (n-1)} \sum_{i \ne j} \frac{U_i \dot{U}_j + U_j \dot{U}_i}{2} h^{-1/2} K_{ij} (\beta; h).
        \end{split}
    \end{equation}
    Observe that, by the law of iterated expectation, $\E[(U_i \dot{U}_j + U_j \dot{U}_i) h^{-1/2} K_{ij} (\beta; h)] = 0$.
    Hence, the Hoeffding decomposition yields
    \begin{equation}
        \frac{\sqrt{n}}{n (n-1)} \sum_{i \ne j} \frac{U_i \dot{U}_j + U_j \dot{U}_i}{2} h^{-1/2} K_{ij} (\beta; h)
        = 2\sqrt{n} \mbb{U}_n^{(1)} (\beta) + \sqrt{n} \mbb{U}_n^{(2)} (\beta),
    \end{equation}
    where $\mbb{U}^{(k)}_n(\beta) \ (k = 1, 2)$ is a completely degenerate $U$-process defined as
    \begin{equation}
        \begin{split}
            \mbb{U}^{(1)}_n (\beta) = \ &\frac{1}{n} \sum_{i = 1}^n 
            \E\left[ \frac{U_i \dot{U}_j + U_j \dot{U}_i}{2\sqrt{h}}K_{ij}(\beta; h) \mid U_i, \dot{U}_i, X_i \right], \\
            \mbb{U}^{(2)}_n (\beta) = \ &\frac{1}{n (n-1)} \sum_{i \ne j}
            \left\{ \frac{U_i \dot{U}_j + U_j \dot{U}_i}{2\sqrt{h}} K_{ij}(\beta; h)   \right. \\
            &\left. - \E\left[ \frac{U_i \dot{U}_j + U_j \dot{U}_i}{2\sqrt{h}} K_{ij}(\beta; h) \mid U_i, \dot{U}_i, X_i \right]
            - \E\left[ \frac{U_i \dot{U}_j + U_j \dot{U}_i}{2\sqrt{h}} K_{ij}(\beta; h) \mid U_j, \dot{U}_j, X_j \right] \right\}.
        \end{split}
    \end{equation}
    We first show that $\sqrt{n} \sup_{\beta \in B_n} |\mbb{U}^{(1)}_n (\beta)| \to_{p} 0$.
    Consider the following class of functions:
    \begin{equation}
            \mathcal{H}_h := \left\{ (U_i, \dot{U}_i, X_i, U_j, \dot{U}_j, X_j) \mapsto \frac{U_i \dot{U}_j + U_j \dot{U}_i}{2 \sqrt{h}} K\left( \frac{(X_i - X_j)^{\top}\beta}{h} \right) : \beta \in B_n \right\}
    \end{equation}
    We derive the bound on the covering number for $\mc{H}_h$. A class of functions
    \[
       \mc{L}_{h} :=  \left\{  (U_i, \dot{U}_i, X_i, U_j, \dot{U}_j, X_j) \mapsto \frac{(X_i - X_j)^{\top} \beta }{h} : \beta \in B_n \right\}
    \]
    is a subset of a finite-dimensional vector space. 
    Hence, $\mc{L}_{h}$ is VC-subgraph by Lemma 2.6.16 of \cite{VaartWellner2023}.
    Because $K(\cdot)$ is of bounded 1-variation from Assumption~\ref{as:kernel}$(ii)$, Lemma 3.6.11 of \cite{GineNickl2016} implies that $K(\cdot)$ can be expressed as a composition of functions $K = g_2 \circ g_1$,
    where $g_1$ is nondecreasing with $0 \le g_1 \le \nu_1(K)$ and $g_2$ is Lipschitz continuous.
    By Lemma 2.6.20$(viii)$ of \cite{VaartWellner2023}, a class of functions
    \[
        g_1(\mc{L}_{h}) := 
        \left\{  (U_i, \dot{U}_i, X_i, U_j, \dot{U}_j, X_j) \mapsto g_1 \left( \frac{(X_i - X_j)^{\top} \beta }{h} \right) : \beta \in B_n \right\}
    \]
    is VC-subgraph as well.
    Treating a constant $\nu_1(K)$ as an envelope function for $g_1(\mc{L}_{h})$, it follows from Theorem 2.6.7 of \cite{VaartWellner2023} that there exist finite constants $A$ and $v$ satisfying 
    \begin{equation}
        \sup_{Q} N(g_1(\mc{L}_{h}), \| \cdot \|_{Q, 2}, \ve \| \nu_1(K) \|_{Q, 2}) \le (A/\ve)^{v},
    \end{equation}
    for $0 < \ve < 1$.
    Subsequently, because $g_2$ is Lipschitz continuous, for a class of functions
    \[
        K(\mc{L}_{h}) :=
        \left\{  (U_i, \dot{U}_i, X_i, U_j, \dot{U}_j, X_j) \mapsto K \left( \frac{(X_i - X_j)^{\top} \beta }{h} \right) : \beta \in B_n \right\}, 
    \]
    Lemma A.6 of \cite{ChernozhukovChetverikovKato2014aos} yields the bound
    \[
        \sup_{Q} N(K(\mc{L}_{h}), \| \cdot \|_{Q, 2}, \ve \| K_{\sup} \|_{Q, 2}) \le (A/\ve)^{v},
    \]
    for $0 < \ve < 1$ with some finite constant $K_{\sup}$ serving as an envelope for $K(\mc{L}_{h})$.
    Observe that $H_h := K_{\sup} (|U_i||\dot{U}_j| + |U_j||\dot{U}_i|)/(2 \sqrt{h})$ is a valid envelope for $\mc{H}_{h}$.
    Applying Lemma A.6 of \cite{ChernozhukovChetverikovKato2014aos} again, we obtain the bound 
    \begin{equation}
        \sup_{Q} N(\mc{H}_h, \| \cdot \|_{Q, 2}, \ve \| H_h \|_{Q, 2}) \le (A/\ve)^v.
    \end{equation}
    Then, under the null hypothesis, note that 
    \begin{equation}
        \sup_{g \in \mc{H}_h} \sqrt{\E[\E[g | U_i, \dot{U}_i, X_i]^2]} = \sup_{\beta \in B_n} \sqrt{ \E[U_i^2 \E[\dot{U}_j / (2 \sqrt{h}) K_{ij}(\beta; h) \mid U_i, \dot{U}_i, X_i]^2]}.
    \end{equation}
    For the inner conditional expectation, H\"older's inequality gives that
    \begin{equation}
        | \E[\dot{U}_j / (2 \sqrt{h}) K_{ij}(\beta; h) \mid U_i, \dot{U}_i, X_i] |
        \le h^{-1/2} \E[|\dot{U}_j|^3]^{1/3} \E[K_{ij}(\beta; h)^{3/2} \mid X_i]^{2/3}.
    \end{equation}
    Using the change of variable and Assumptions~\ref{as:kernel}$(i)$ and \ref{as:single_direction}$(ii)$, $\sup_{\beta \in B_n}\E[K_{ij}(\beta; h)^{3/2}|X_i]^{2/3} \lesssim h^{2/3}$.
    Combining this with Assumption~\ref{as:moment}$(iii)$, we obtain 
    \begin{equation}
        \sup_{g \in \mc{H}_h} \sqrt{\E[\E[g | U_i, \dot{U}_i, X_i]^2]} \lesssim h^{1/6}.
    \end{equation}
    Meanwhile, observe that
    \begin{equation}
        \sqrt{\E [ \E[H_h \mid U_i, \dot{U}_i, X_i]^2]} = K_{\sup} / (2 \sqrt{h}) \sqrt{\E[ \E[|U_i| |\dot{U}_j | + |U_j| |\dot{U}_i| \mid U_i, \dot{U}_i, X_i]^2 ]}.
    \end{equation}
    If $\sqrt{\E[ \E[|U_i| |\dot{U}_j | + |U_j| |\dot{U}_i| \mid U_i, \dot{U}_i, X_i]^2 ]} = 0$, $\sqrt{n} \sup_{\beta \in B_n} |\mbb{U}^{(1)}_n (\beta)| = 0$ trivially holds.
    So assume that $\sqrt{\E[ \E[|U_i| |\dot{U}_j | + |U_j| |\dot{U}_i| \mid U_i, \dot{U}_i, X_i]^2 ]}  > 0$.
    Then, there exists a finite positive constant $\mc{C}$ such that, for sufficiently large $n$,
    \begin{equation}
        \sup_{g \in \mc{H}_h} \sqrt{\E[\E[g | U_i, \dot{U}_i, X_i]^2]} \le \mc{C} h^{1/6} \le \sqrt{\E [ \E[H_h \mid U_i, \dot{U}_i, X_i]^2]}. 
    \end{equation}
    Therefore, by the local maximal inequality for U-processes \citep[Corollary 5.3 of][]{ChenKato2020ptrf},
    \begin{equation}
        \sqrt{n} \E \left[ \sup_{\beta \in B_n} |\mbb{U}^{(1)}_n (\beta)| \right]
        \lesssim h^{1/6} \sqrt{\log \left( \frac{1}{h}\right)} + \frac{\sqrt{\E \left[ \left\{ \max_{1 \le i \le n} \E[|U_i| |\dot{U}_j| + |\dot{U}_i| |U_j| \mid U_i, \dot{U}_i, X_i] \right\}^2 \right]}}{\sqrt{hn}} \log \left( \frac{1}{h}\right).
    \end{equation}
    By the triangle inequality, observe that
    \begin{equation}\label{lem:proof:U_bound_maximal}
        \begin{split}
        &\sqrt{\E \left[ \left\{ \max_{1 \le i \le n} \E[|U_i| |\dot{U}_j| + |\dot{U}_i| |U_j| \mid U_i, \dot{U}_i, X_i] \right\}^2 \right]} \\
        \le \ &(\E[|U_i|] \lor \E[|\dot{U}_i|]) \left\{ \sqrt{\E[\{ \max_{i = 1, \dots, n} |U_i| \}^2]} + \sqrt{\E[\{ \max_{i = 1, \dots, n} |\dot{U}_i| \}^2]}\right\}.
        \end{split}
    \end{equation}
    In view of Assumption~\ref{as:moment}$(iii)$, Lemmas 2.2.1 and 2.2.2 of \cite{VaartWellner2023} show that the right side of the above display is bounded by $\sqrt{\log(1 + n)}$ up to some universal constant.
    It now follows that 
    \begin{equation}
         \sqrt{n} \E \left[ \sup_{\beta \in B_n} |\mbb{U}^{(1)}_n (\beta)| \right]
         \lesssim h^{1/6} \sqrt{\log (1/h)} + \frac{\sqrt{\log n} \log (1/h)}{\sqrt{hn}}.
    \end{equation}
    By Assumption~\ref{as:kernel}$(iii)$, the right side converges to zero.
    By Markov's inequality, $\sqrt{n} \sup_{\beta \in B_n} |\mbb{U}^{(1)}_n (\beta)| \to_p 0$ follows.

    We then show that $\sqrt{n} \sup_{\beta \in B_n} |\mbb{U}^{(2)}_n (\beta)| \to_{p} 0$.
    Recall that an envelope function for $\mc{H}_h$ is
    $H_h = K_{\sup} (|U_i| |\dot{U}_j| + |U_j| |\dot{U}_i|) / (2 \sqrt{h})$.
    Observe that $\sqrt{\E[H_h^2]} = K_{\sup} / (2 \sqrt{h}) \sqrt{\E[(|U_i||\dot{U}_j| + |U_j||\dot{U}_i|)^2]}$.
    Furthermore, observe that the $L_2$ norm of the maximum of $H_h$ is bounded as follows:
    \begin{equation}
        \begin{split}
            &\sqrt{\E \left[ \left\{ \max_{1 \le i \le \lfloor n/2 \rfloor} \frac{K_{\sup}}{2 \sqrt{h}}  (|U_{2i - 1}| |\dot{U}_{2i}| + |U_{2i}| |\dot{U}_{2i - 1}|) \right\}^2 \right]} \\
            \lesssim & \frac{1}{\sqrt{h}} \sqrt{\E \left[ \left\{ \max_{1 \le i \le \lfloor n/2 \rfloor} |U_{2 i - 1}| |\dot{U}_{2i}| \right\}^2 \right]} \\
            \le & \frac{1}{\sqrt{h}} \sqrt{\E\left[ \left\{ \max_{1 \le i \le \lfloor n/2 \rfloor} |U_{2i-1}| \right\}^2 \right]}
            \sqrt{\E\left[ \left\{ \max_{1 \le i \le \lfloor n/2 \rfloor} |\dot{U}_{2i}| \right\}^2 \right]} \\
            \lesssim & \frac{1}{\sqrt{h}} \log(1 + n),
        \end{split}
    \end{equation}
    where the last inequality follows from the same maximal inequality used to establish \eqref{lem:proof:U_bound_maximal}.
    If $\sqrt{\E[(|U_i||\dot{U}_j| + |U_j||\dot{U}_i|)^2]} = 0$, $\sup_{\beta \in B_n} |\mbb{U}_n^{(2)} (\beta)| = 0$ trivially holds.
    So assume 
    \[\sqrt{\E[(|U_i||\dot{U}_j| + |U_j||\dot{U}_i|)^2]} > 0.\]
    It now follows from the local maximal inequality for U-processes that 
    \begin{equation}
        \sqrt{n} \E \left[ \sup_{\beta \in B_n} |\mbb{U}_n^{(2)}(\beta)| \right] \lesssim \frac{1}{\sqrt{hn}} + \frac{\log n}{n \sqrt{h}},
    \end{equation}
    which converges to zero by Assumption~\ref{as:kernel}$(iii)$. 
    By Markov's inequality, $\sqrt{n} \sup_{\beta \in B_n} |\mbb{U}^{(2)}_n (\beta)| \to_{p} 0$ follows.
    This completes the proof.
\end{proof}

\begin{lemma}\label{lem:common_envelope_bound}
    Suppose that the assumptions of Proposition~\ref{prop:null} hold. Then,
    \begin{equation}
            \sup_{\beta \in B_n} \frac{1}{n (n-1)} \sum_{i \ne j} D_i D_j h^{-1/2} K_{ij}(\beta; h) \to_{p} 0,
    \end{equation}
    where $D_i := 1 + |U_i| + \| \dot{U}_i \| + M_i$.
\end{lemma}
\begin{proof}
    Write 
    \begin{equation}
        S_n(\beta) := \frac{1}{n(n-1)} \sum_{i \ne j} D_i D_j h^{-1/2} K_{ij}(\beta; h).
    \end{equation}
    By the triangle inequality, the definition of $B_n$, and Assumption~\ref{as:kernel}$(ii)$,
    \begin{equation}
        \sup_{\beta \in B_n} S_n(\beta) \lesssim S_n(\beta^{(0)}) + \frac{r_n}{n(n-1)} \sum_{i \ne j} D_i D_j \| X_i - X_j \|.
    \end{equation}
    By an argument similar to that in the proof of Lemma~\ref{lem:first_order_mixed}, using H\"older's and Markov's inequalities, the first term, $S_n(\beta^{(0)})$, converges to zero in probability.
    For the second term, by Assumptions~\ref{as:moment}$(i)$, $(iii)$ and $(iv)$ in conjunction with H\"older's inequality, $\mathbb{E}[D_i D_j \| X_i - X_j \|]$ is finite.
    Hence, by Markov's inequality and the fact that $r_n \to 0$, this term converges to zero in probability as well.
    This completes the proof.
\end{proof}

\mathtoolsset{showonlyrefs=true}
\numberwithin{equation}{section}


\bibliographystyle{asa} 
\bibliography{refs}

\end{document}